%% file: main_v7.tex
\documentclass[a4paper,11pt]{article}
\usepackage[margin=1in]{geometry}
\usepackage{amsmath,amssymb,bm}
\usepackage{graphicx,xcolor,hyperref}
\graphicspath{{./}{figures/}}
\usepackage[numbers,sort&compress]{natbib}
\providecommand{\doi}[1]{\href{https://doi.org/#1}{\nolinkurl{#1}}}
\providecommand{\natexlab}[1]{#1}

\newcommand{\eps}{\varepsilon}
\newcommand{\vphi}{v_\phi}
\newcommand{\mpl}{M_{\rm Pl}}

\newcommand{\Tr}{\operatorname{Tr}}
\newcommand{\dd}{\mathrm d}

\usepackage{subcaption}
\newcommand{\figureasset}[2]{%
  \begin{minipage}[c][#2][c]{\linewidth}\centering
  \IfFileExists{#1}{\includegraphics[width=\linewidth,height=#2,keepaspectratio]{#1}}{%
    \IfFileExists{figures/#1}{\includegraphics[width=\linewidth,height=#2,keepaspectratio]{figures/#1}}{%
      \fbox{\parbox[c][\dimexpr#2-2\fboxsep-2\fboxrule\relax][c]{\dimexpr\linewidth-2\fboxsep-2\fboxrule\relax}{\centering
      Figure placeholder\\[2mm]\texttt{\detokenize{#1}}}}}}%
  \end{minipage}}

\title{Probing Froggatt-Nielsen Charge Textures with Gravitational Waves from Global Cosmic Strings}
\author{Mu-Chun Chen$^{1}$, Anish Ghoshal$^{2}$, Cameron Moffett-Smith$^{1}$\\[2mm]\small $^1$Department of Physics and Astronomy, University of California, Irvine, California, U.S.A.\\\small $^2$Department of Physics and Astronomy, University of Sussex, Brighton BN1 9RH, United Kingdom}
\date{}
\begin{document}\maketitle
\begin{abstract}
We investigate the possibility of probing Froggatt-Nielsen charges through gravitational waves from global cosmic strings. The Froggatt-Nielsen mechanism generates the fermion hierarchies through integer powers of a symmetry-breaking parameter, although the charges themselves are difficult to test. We consider a global $U(1)_{\rm FN}$ model with three right-handed neutrinos, in which the seesaw relates a charge texture and the measured neutrino scale to a distribution of flavour-breaking scales. The result depends on the relative sign of the right-handed-neutrino charges in the Dirac and Majorana exponents. For the same-sign branch, the RHN suppression factors cancel exactly and the inferred scale is set by the lepton-doublet charges. For the opposite-sign branch, the largest RHN charge controls the scale, with a shift of $\varepsilon^{-4}$ for each unit increase in that charge. We use the exact matrix seesaw and marginalize over the flavour coefficients to obtain the scale distribution. We then calculate the associated Goldstone radiation, dark-radiation constraints, and stochastic gravitational-wave background. These cosmological observables depend on one scale and constrain the effective seesaw power. Consequently, textures with the same effective power can be cosmologically degenerate across the two branches. We assume that the colour anomaly of $U(1)_{\rm FN}$ vanishes, so the Goldstone boson is not the QCD axion.
\end{abstract}
\section{Introduction}\label{main:intro}
The Standard Model leaves the origin of fermion masses and mixing unexplained~\cite{Feruglio:2015jfa,Xing:2019vks}. In the Froggatt-Nielsen (FN) mechanism, a horizontal symmetry generates hierarchies through integer powers of a small symmetry-breaking parameter~\cite{Froggatt:1978nt,Leurer:1992wg,Leurer:1993gy}. Different charges can nevertheless reproduce the data once order-one coefficients are varied~\cite{Rev:Ibe2024,Rev:Cornella2023,Rev:Cornella2025}. A cosmological observable associated with the symmetry-breaking field can supply additional information.

A global FN symmetry restored after inflation and subsequently broken produces global strings. Their tension depends on the flavon vacuum expectation value. The network radiates predominantly Goldstone bosons, with a smaller gravitational-wave (GW) component. The stochastic background and Goldstone dark radiation can both constrain the breaking scale~\cite{Chang:2019mza,Chang:2021afa}. Logarithmic evolution and particle emission introduce uncertainties in extrapolating simulations~\cite{Gorghetto:2018myk,Gorghetto:2020qws,BaezaBallesteros:2023say}.

GW probes of high-scale neutrino physics include phase transitions, $B-L$ strings and unified theories~\cite{Okada:2018xdh,Dror:2019syi,Fu:2023nrn,Fu:2023mdu}. Gauged FN strings give complementary GW and laboratory flavour constraints~\cite{Blasi:2024vew}. Colour-anomalous flavour symmetries instead give axion cosmology~\cite{Rev:Babu2026,Rev:Ema2016,Rev:Calibbi2016,Rev:Gorghetto2021}. Here we assume zero colour anomaly and a long-lived global network.

We ask which charge information survives the full seesaw map. Same-sign RHN suppressions can cancel~\cite{Rev:Altarelli2002}. The absolute-value prescription also admits an opposite-sign branch in which RHN powers survive. The inferred scale constrains an effective seesaw power, broadened by coefficient uncertainty. Equal powers across branches remain cosmologically degenerate. We describe the map below and then its observable consequences. The appendices retain the full derivations, benchmarks and qualifications.

\clearpage
\section{FN charges and the seesaw scale}\label{main:model}
\subsection{Model assumptions}
We take $q_\phi=-1$, a neutral Higgs, and three right-handed neutrinos (RHNs). In four-component notation,
\[
 n^D_{ij}=q_{N_j}-q_{L_i},\qquad n^N_{ij}=q_{N_i}+q_{N_j}.
\]
Positive signed exponents require $\phi$ insertions and negative ones $\phi^\dagger$, giving absolute-value suppression powers. Our normalization is
\begin{align}
 \langle\phi\rangle&=\frac{\vphi}{\sqrt2},\quad
 \eps=\frac{\vphi}{\sqrt2\Lambda}=0.22,\notag\\
 (M_D)_{ij}&=v_Hc^D_{ij}\eps^{|n^D_{ij}|},\quad
 (M_N)_{ij}=\Lambda c^N_{ij}\eps^{|n^N_{ij}|},
 \label{main:masses}
\end{align}
with $v_H=v/\sqrt2\simeq174\,\mathrm{GeV}$ and $C_N=C_N^T$. Appendix~\ref{sec:model} gives every effective operator, the charge checks and scalar analysis. The messenger normalization of FN-neutral Majorana entries is additional UV input, retained explicitly in that appendix. At fixed light-neutrino mass, changing a bare Majorana normalization changes the inferred breaking scale. Entries with nonzero FN charge are generated by the corresponding flavon operator, while an invariant bilinear has a free bare coefficient. The identification with the messenger scale is therefore part of the model hypothesis for classes containing neutral entries.

We assume $\mathcal A=\sum_i(2q_{Q_i}-q_{u_i}-q_{d_i})=0$. Otherwise the Goldstone is the QCD axion, changing both the abundance and network evolution. Appendix~\ref{sec:anomaly} retains the conditions on quark charges and the alternative of neutral quarks. The lepton analysis is independent of which realizes zero anomaly.

The cosmology assumes restoration after inflation, radiation domination after reheating and negligible explicit breaking during relevant emission epochs. With $T_c\simeq\sqrt{\lambda_\phi/c_T}\,\vphi$, restoration needs $T_{\max}>T_c$ and the contributing species populated. The temperature and EFT qualifications remain in Appendix~\ref{sec:model}. We impose $M_{N_i}<\Lambda$ and $m_\sigma<\Lambda$, and use $\vphi\lesssim10^{16}\,$GeV as the thermal restoration limit.

The symmetry-breaking scalar sector is described by
\begin{equation}
 V=-\mu_H^2H^\dagger H+\lambda_H(H^\dagger H)^2
 -\mu_\phi^2|\phi|^2+\lambda_\phi|\phi|^4
 +\lambda_{H\phi}H^\dagger H|\phi|^2 .
 \label{main:potential}
\end{equation}
The angular mode is massless for an exact symmetry. In the decoupling limit the radial mass is $m_\sigma^2\simeq2\lambda_\phi\vphi^2$, setting the string core width $\delta\simeq m_\sigma^{-1}$. The vacuum must satisfy boundedness and a positive CP-even Hessian determinant. Requiring the radial mode below the messenger scale gives $\lambda_\phi<1/(4\eps^2)\simeq5.17$ in this limit. This is an EFT hierarchy condition. Perturbative unitarity and running impose separate restrictions on the quartics.

\subsection{Matrix cancellation and charge branches}
The tree-level seesaw is $m_\nu=-M_DM_N^{-1}M_D^T$~\cite{Minkowski:1977sc,Rev:Yanagida1979,Rev:GellMann1979,Rev:Glashow1980,Rev:Mohapatra1980}. Related FN-controlled seesaw matrices were studied in refs.~\cite{Rev:Kamikado2008,Rev:Altarelli2002}; the construction of ref.~\cite{Rev:Kamikado2008} uses two FN fields. If
\[
 |n^D_{ik}|=b_i+a_k,\qquad |n^N_{kl}|=a_k+a_l,
\]
then $D_L=\operatorname{diag}(\eps^{b_i})$, $D_N=\operatorname{diag}(\eps^{a_k})$ give
\begin{align}
 M_D&=v_HD_LC_DD_N,\quad M_N=\frac{\vphi}{\sqrt2\eps}D_NC_ND_N,\notag\\
 m_\nu&=-\frac{\sqrt2v_H^2\eps}{\vphi}D_LC_DC_N^{-1}C_D^TD_L.
 \label{main:cancel}
\end{align}
The cancellation is exact for general complex $C_D$ and nonsingular symmetric $C_N$. Coefficient dependence remains, and a nearly singular inverse can upset the power counting. Appendix~\ref{sec:flavour} gives the factorisation criterion, proof and numerical checks.

Factorisability alone is insufficient to establish RHN-charge independence. For universal charges, a constant shift between the exponent vectors can move the dependence into $b_i$. The branch of the absolute values determines the physical result. Taking $q_{N_k}\geq0$, we obtain the following cases.
In the same-sign branch, $q_{N_k}-q_{L_i}\geq0$ for every entry. Then $a_k=q_{N_k}$, $b_i=-q_{L_i}$ and
\begin{equation}
 (m_\nu)_{ij}\sim\frac{v_H^2}{\vphi}\eps^{1-q_{L_i}-q_{L_j}}.
 \label{main:same}
\end{equation}
A unit increase of the common doublet charge raises the inferred scale by $\eps^{-2}=20.66$ at fixed neutrino mass.

On the opposite-sign branch, $q_{N_k}-q_{L_i}\leq0$ for all entries. Defining $\widetilde D_L=\operatorname{diag}(\eps^{q_{L_i}})$,
\begin{equation}
 m_\nu=-\frac{\sqrt2v_H^2\eps}{\vphi}
 \widetilde D_LC_DD_N^{-2}C_N^{-1}D_N^{-2}C_D^T\widetilde D_L.
 \label{main:opposite}
\end{equation}
For generic coefficients the largest RHN charge controls the leading power,
\begin{equation}
 (m_\nu)_{ij}\sim\frac{v_H^2}{\vphi}\eps^{1+q_{L_i}+q_{L_j}-4q_N^{\max}}.
 \label{main:oppositepower}
\end{equation}
The dominant direction is the lightest RHN. A unit increase of $q_N^{\max}$ raises the inferred scale by $\eps^{-4}=426.9$. Universal charges admit $b_i=q_{L_i}-2q_N$, reproducing this dependence even with formal common factorisation. Zero Dirac exponents belong to both branches. Mixed signs require the exact matrix calculation.

A single-direction estimate relates the scale to an effective power,
\begin{equation}
 \vphi\simeq\frac{\sqrt2v_H^2}{m_\nu^{\rm typ}}C_{\rm eff}\eps^{p_{\rm eff}},
 \quad p_{\rm eff}=2n_D-n_N+1.
 \label{main:effective}
\end{equation}
At $m_\nu^{\rm typ}=0.05\,$eV the prefactor is $8.57\times10^{14}\,$GeV. In three families the cofactors and determinant enter the leading powers. This estimate interprets the full numerical solution, with cancellations or enhancements retained in its coefficient combinations.

For common doublet suppression $b_i=b$, the cancellation gives $m_\nu\sim(v_H^2/\vphi)\eps^{2b+1}$. Increasing $b$ by one lowers the inferred scale by $\eps^2$, whereas increasing the common doublet charge by one raises it by $\eps^{-2}$ in the same-sign branch. The distinction matters when interpreting the equally spaced benchmark curves. Their two-unit charge steps produce $\eps^{-4}$ spacing without RHN-charge sensitivity. The common coefficient matrix remains responsible for the continuous mixing angles.

The general factorisation test is algebraic. For the Dirac exponent matrix, every additive rectangular minor must vanish. One can then recover row and column exponent vectors using any reference row and column. The Majorana exponents must use the same RHN vector. Auxiliary factors can be negative even though each physical matrix entry retains its nonnegative absolute-value exponent. Appendix~\ref{sec:flavour} supplies the explicit proof and the shift freedom needed to compare decompositions. In mixed-branch cases a nominal contraction power can flag RHN sensitivity, but cofactors in the inverse prevent treating that indicator as the full light-neutrino exponent.

\clearpage
\section{From flavour data to cosmological signals}\label{main:inference}
\subsection{Coefficient inference}
We fit two charged-lepton ratios, the solar-to-atmospheric splitting ratio and three PMNS angles. The complete inputs, scale-matching discussion and threshold estimates remain in Appendix~\ref{sec:stats}. A joint quark and lepton fit would require the further observables described there.

For $c^f_{ij}=r^f_{ij}e^{i\varphi^f_{ij}}$, the baseline prior is uniform in $\ln r$ over $[\ln(1/2),\ln2]$ and in phase over $[0,2\pi)$. The intervals $[1/3,3]$ and $[1/5,5]$ test prior dependence. Magnitudes extending to $4\pi$ are not the order-one baseline. The likelihood prescription is
\begin{equation}
 \mathcal L_{\rm flav}\propto e^{-\chi^2_{\rm flav}/2},\quad
 \chi^2_{\rm flav}=\sum_a\frac{\mathrm{ln}^2 [O_a^{\rm th}/O_a^{\rm exp}]}
 {(\sigma_{a,\rm exp}/O_a^{\rm exp})^2+\sigma_{a,\rm th}^2},\quad \sigma_{\rm th}=\ln3.
 \label{main:likelihood}
\end{equation}
The arguments of the observables and the full statistical definitions are in Appendix~\ref{sec:stats}. Evidence records the coefficient volume supporting a fit.

We retain $U_{\rm PMNS}=U_{eL}^\dagger U_\nu$, obtaining charged masses by biunitary diagonalization and Majorana masses by Takagi factorisation. A pivoted solve $M_NX=M_D^T$ gives $m_\nu=-M_DX$. The residuals and condition-number tests are in Appendix~\ref{sec:flavour}. For masses $\widetilde m_i$ evaluated at $\vphi^{\rm ref}$ in normal ordering,
\begin{equation}
 \vphi=\vphi^{\rm ref}\sqrt{\frac{\Delta\widetilde m_{31}^2}{\Delta m_{31,\rm obs}^2}}.
 \label{main:rescale}
\end{equation}
This fixes the atmospheric splitting exactly when RGE running of neutrino masses is neglected. Overall rescaling preserves mixing and mass ratios. The solar ratio, angles and phases determine the remaining likelihood weights.

The reported scale distribution is the likelihood-weighted distribution of the rescaled coefficient draws, summarized by median and central $68\%$ and $95\%$ intervals. Appendix~\ref{sec:stats} retains the posterior expression and the induced scale distribution, alongside the convergence and sampling tables. A median marker can exclude a class only for negligible posterior width.

For completeness, the scale distribution is written in the analysis as
\begin{equation}
 p(\vphi|D,\mathcal C)\propto\int\dd\bm c\,
 \mathcal L_{\rm flav}(D|\vphi,\bm c,\mathcal C)\pi(\bm c)\delta(\vphi-\vphi(c)).
 \label{main:posterior}
\end{equation}
Here $D$ is the data, $\mathcal C$ a charge class, and $\vphi$ is fixed for each coefficient draw such that $\vphi=\vphi(c)$ through eq. \ref{eq:rescale}. The rescaling procedure and the induced scale distribution are retained in Appendix~\ref{sec:stats}. Assignments giving identical ordered exponent matrices up to simultaneous family permutations and overall charge reversal are stored as one class. The scan builds every mass matrix before applying the numerical and hierarchy cuts.

The breadth of the coefficient prior affects a class comparison. With $N_c$ independent magnitudes in a logarithmic range, its volume grows as $(2\ln R)^{N_c}$. For dozens of coefficients this gives substantial freedom to compensate charge hierarchies, explaining why broad intervals can produce good minimum fits for many assignments. Prior-weighted fit fractions quantify the fraction supporting the data. Sampling convergence and the agreement of independent seeds are separate checks on the numerical precision of this procedure.

\subsection{Radiation from the network}
The tension contains the global-string logarithm,
\begin{equation}
 \mu(t)\simeq\pi\vphi^2\mathcal N(t)+\mu_{\rm core},\quad
 \mathcal N(t)=\ln[t\sqrt{2\lambda_\phi}\vphi],\quad
 G\mu\simeq\frac{\mathcal N\vphi^2}{8\mpl^2}.
 \label{main:tension}
\end{equation}
The epoch of the quoted tension matters. The long-string density is approximately $\xi\mu/t^2$, with logarithmic network evolution inferred from simulations~\cite{Gorghetto:2018myk,Gorghetto:2020qws,Chang:2021afa}. Appendix~\ref{sec:gw} retains the vortex derivation and network definitions.
A loop starts with $\ell_i=\alpha t_i$ and emits $P_{\rm GW}=\Gamma_{\rm GW}G\mu^2$ and $P_a=\Gamma_a\vphi^2$~\cite{Chang:2019mza,Chang:2021afa}. Conservation gives $\dd(\mu\ell)/\dd t=-P_{\rm GW}-P_a$. The power ratio is $(\Gamma_{\rm GW}/\Gamma_a)G\pi^2\vphi^2\mathcal N^2$. For sub-Planckian scales, particle emission typically dominates and shortens the lifetime relative to local strings of equal tension~\cite{BaezaBallesteros:2023say}. Neglecting logarithmic variation over a lifetime gives eq.~\eqref{eq:ellevol}.

The present spectrum is the harmonic and emission-time integral of eq.~\eqref{eq:Omega}, using the physical loop distribution and powers normalized to $P_{\rm GW}$~\cite{Auclair:2019wcv,Chang:2021afa}. Radiation domination gives a broad approximately plateau-like spectrum, modified by the logarithm and relativistic degrees of freedom. The matter era changes the low-frequency slope. The full expression, harmonic prescriptions and frequency-temperature relation remain in Appendix~\ref{sec:gw}.

The spectrum is assembled explicitly as
\begin{equation}
 \Omega_{\rm GW}(f)=\frac{1}{\rho_c}\sum_{k=1}^{k_{\max}}\frac{2k}{f}
 \int_{t_{\rm form}}^{t_0}\dd t
 \left(\frac{a(t)}{a_0}\right)^5
 P_k(t)n\!\left(\frac{2k}{f}\frac{a(t)}{a_0},t\right).
 \label{main:spectrumintegral}
\end{equation}
Here $\rho_c=3H_0^2/(8\pi G)$ and $n(\ell,t)$ is the number density per unit physical loop length. Four powers of the scale factor redshift the emitted radiation and the fifth comes from the loop-length delta-function conversion. Cusp-dominated radiation is often modelled with harmonic power $k^{-4/3}$ and kink-dominated radiation with $k^{-5/3}$, normalized by the finite sum. Global-loop harmonic spectra are model dependent, so the exponent and cutoff belong to the uncertainty treatment.

Goldstone injection obeys $\dot\rho_a+4H\rho_a=\mathcal P_a$. For decoupled relativistic quanta after electron-positron annihilation,
\begin{equation}
 \Delta N_{\rm eff}=\frac{\rho_a+\rho_{\rm GW}}{\rho_\gamma}
 \frac87\left(\frac{11}{4}\right)^{4/3}.
 \label{main:neff}
\end{equation}
The abundance and GW spectrum follow from a common history. The injection integral, accumulation logarithm and adopted Planck and Simons Observatory comparisons remain in Appendix~\ref{sec:gw}~\cite{Rev:Planck2018,Rev:SO2019}.

The detector criterion is
\begin{equation}
 {\rm SNR}_D^2=\mathcal T_D\int_{f_{\min}}^{f_{\max}}\dd f
 \left[\frac{\Omega_{\rm GW}(f)}{\Omega_{{\rm eff},D}(f)}\right]^2 .
 \label{main:snr}
\end{equation}
The effective noise absorbs cross-correlation and overlap-reduction conventions. Reach depends on observing time, configuration, foreground assumptions and threshold. Equation~\eqref{eq:PD} integrates the class posterior over $\mathrm{SNR}_D>\mathrm{SNR}_{\rm th}$, including coefficient, scalar and network parameters. Appendix~\ref{sec:results} retains the exclusion and Bayes-factor definitions.

In radiation domination, an order-one fraction of the long-string energy emitted per Hubble time gives $\mathcal P_a\sim c_a\xi\mu/t^3$. Integrating with $a^4\propto t^2$ produces $\rho_a\sim c_a\xi\mu\ln(t/t_{\rm form})/t^2$. The accumulated dark-radiation fraction therefore contains an additional logarithm as well as the tension dependence. The GW amplitude and dark-radiation density both grow with the breaking scale, and their constraints must be compared within a common network history. Appendix~\ref{sec:gw} retains the exact injection integral and the numerical comparison used for the displayed bounds.

A signal probability concerns a whole coefficient ensemble. For parameters $\theta$ containing coefficients, scale, scalar couplings and network nuisances, the class prediction is
\begin{equation}
 P_D(\mathcal C)=\int\dd\theta\,p(\theta|D_{\rm flav},\mathcal C)
 \Theta[\mathrm{SNR}_D(\theta)-\mathrm{SNR}_{\rm th}].
 \label{main:detection}
\end{equation}
A corresponding exclusion probability uses a cosmological likelihood threshold. A detectable benchmark, a high probability of detection over natural realizations, and exclusion of a complete class are distinct statements. The Bayes-factor interpretation and frequency-dependent upper-limit likelihood for a nondetection are retained in the extended results.

\clearpage
\section{Charge-dependent predictions and limitations}\label{main:results}
\subsection{Breaking scales}
\begin{figure}[tbp]
\centering
\begin{subfigure}{\linewidth}
\figureasset{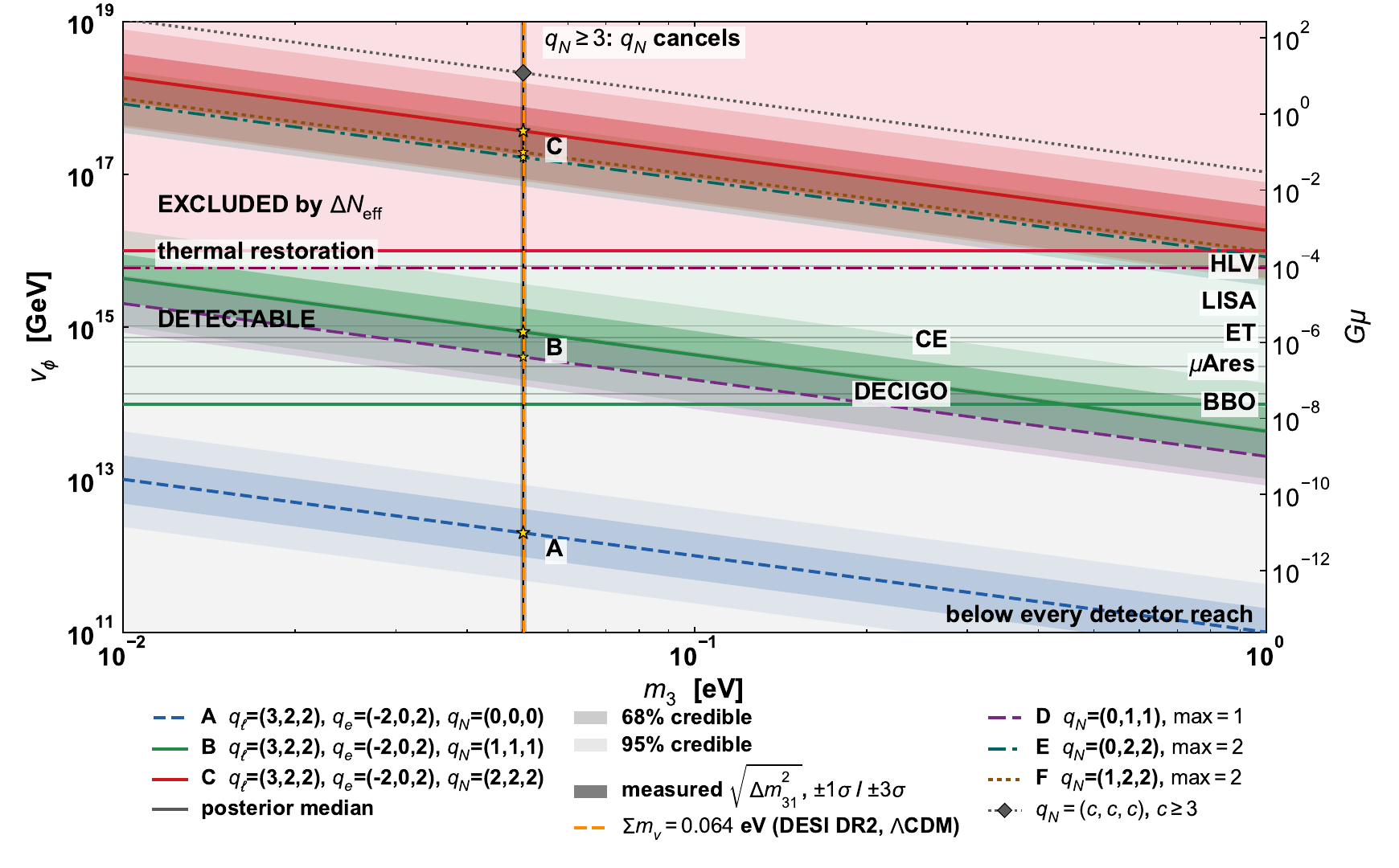}{55mm}
\caption{Opposite-sign, RHN-sensitive textures.}\label{fig:qn}
\end{subfigure}
\begin{subfigure}{\linewidth}
\figureasset{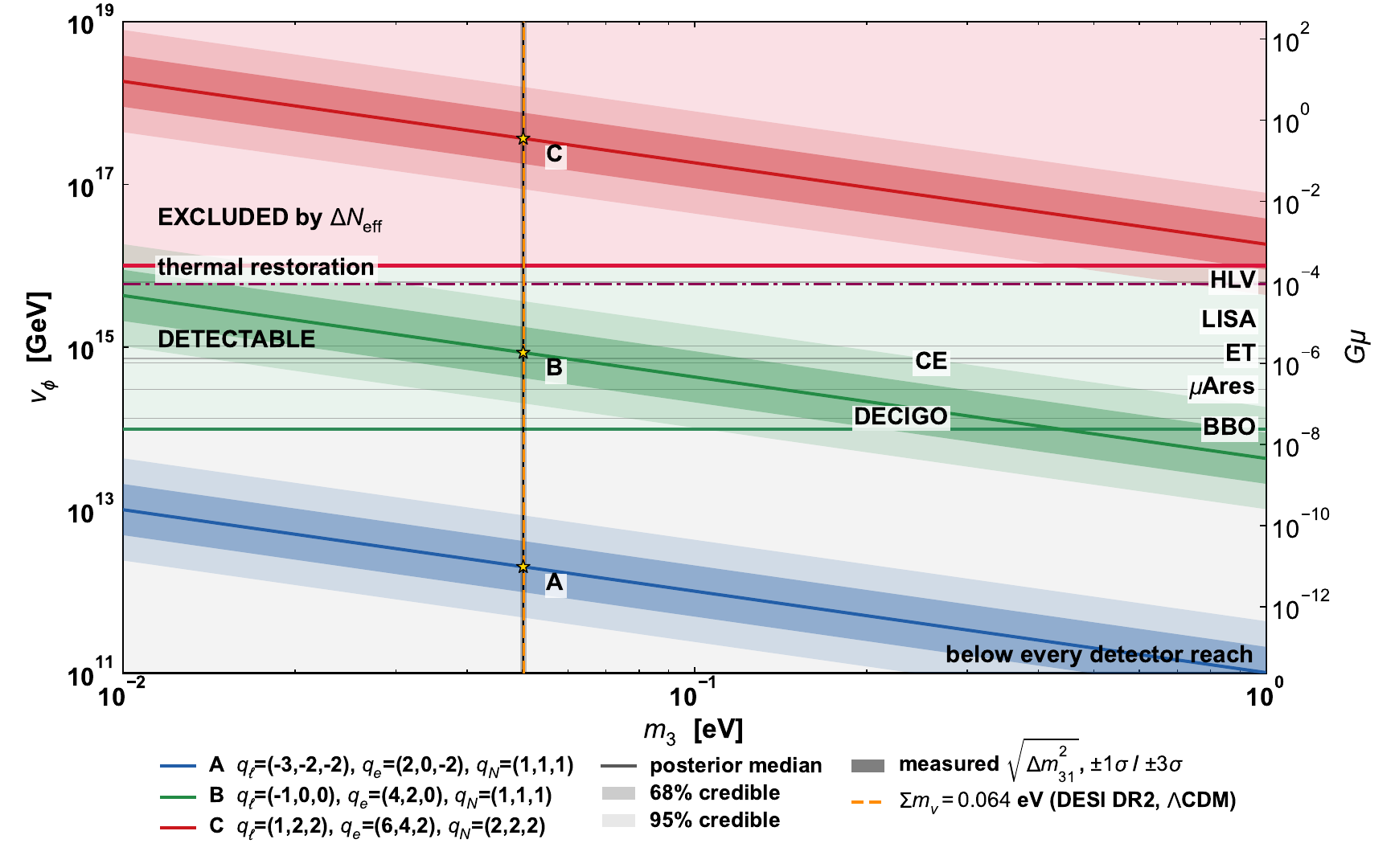}{55mm}
\caption{Same-sign, RHN-cancelling textures.}\label{fig:ql}
\end{subfigure}
\caption{Charge-dependent inference of the flavour-breaking scale. Stars and bands summarize coefficient realizations. Horizontal regions show the adopted cosmological bounds and approximate detector reach. The two sequences have the same geometric spacing but encode different charge dependence. Extended captions and the full benchmark interpretation are retained in Appendix~\ref{sec:results}. Note that the models that lie in the $\Delta N_{\mathrm{eff}}$ exclusion zone satisfy EFT constraints and are included to demonstrate formal extrapolation rather than a physical exclusion as they violate the thermal restoration limit and strings need not form.}\label{main:branchesfig}
\end{figure}

Figure~\ref{main:branchesfig} compares two sequences with the same geometric spacing, assuming $\Lambda_{\rm CDM}$. On the opposite-sign branch, $q_L=(3,2,2)$ and $q_e=(-2,0,2)$ stay fixed while universal RHN charges increase from $(0,0,0)$ through $(1,1,1)$ to $(2,2,2)$. Each unit shift changes the inferred scale by approximately $\eps^{-4}$. The first member retains the FN-neutral Majorana normalization assumption.

On the same-sign branch, $q_L=(-3,-2,-2)$, $(-1,0,0)$ and $(1,2,2)$ shift every doublet charge by two units. The RHN factors cancel, but the doublet shifts again give $\eps^{-4}$ spacing. Accompanying singlet shifts leave the charged-lepton matrices unchanged. The neutrino matrices differ only by an overall power and give identical dimensionless flavour distributions.

\begin{table}[t]
\centering
\begin{tabular}{llllcrc}
\hline
Benchmark & $q_L$ & $q_N$ & branch & $p_{\rm eff}$ & $\vphi$ [GeV] & $C_{\rm eff}$\\
\hline
Fig.~\ref{fig:qn} A & $(3,2,2)$ & $(0,0,0)$ & opposite & $5$  & $2.03\times10^{12}$ & $4.6$\\
Fig.~\ref{fig:qn} B & $(3,2,2)$ & $(1,1,1)$ & opposite & $1$  & $8.68\times10^{14}$ & $4.6$\\
Fig.~\ref{fig:qn} C & $(3,2,2)$ & $(2,2,2)$ & opposite & $-3$ & $3.70\times10^{17}$ & $4.6$\\
D & $(3,2,2)$ & $(0,1,1)$ & opposite & $1$ & $4.07\times10^{14}$ & $2.2$\\
E & $(3,2,2)$ & $(0,2,2)$ & opposite & $-3$ & $1.67\times10^{17}$ & $2.1$\\
F & $(3,2,2)$ & $(1,2,2)$ & opposite & $-3$ & $1.96\times10^{17}$ & $2.4$\\
Fig.~\ref{fig:ql} A & $(-3,-2,-2)$ & $(1,1,1)$ & same & $5$ & $2.02\times10^{12}$ & $4.6$\\
Fig.~\ref{fig:ql} B & $(-1,0,0)$ & $(1,1,1)$ & same & $1$ & $8.64\times10^{14}$ & $4.6$\\
Fig.~\ref{fig:ql} C & $(1,2,2)$ & $(2,2,2)$ & same & $-3$ & $3.69\times10^{17}$ & $4.6$\\
\hline
\end{tabular}
\caption{Analytical branch classification of the displayed benchmarks. The exponent $p_{\rm eff}$ follows from eq.~\eqref{eq:branch_same} or eq.~\eqref{eq:branch_opp} for the $(2,3)$ block. The scale $\vphi$ is the numerical median quoted in section~\ref{sec:results}, and $C_{\rm eff}=\vphi/[(\sqrt2v_H^2/m_\nu^{\rm typ})\eps^{p_{\rm eff}}]$ with $m_\nu^{\rm typ}=0.05\,$eV. Consecutive members of each sequence differ by $\Delta p_{\rm eff}=4$, that is by $\eps^{-4}$ in $\vphi$.}
\label{tab:branches}
\end{table}

The classification in table~\ref{tab:branches} gives $p_{\rm eff}=5,1,-3$ along both sequences. Equal powers across branches give scales within the coefficient spread. Non-universal opposite-sign examples D, E and F have $q_N=(0,1,1)$, $(0,2,2)$ and $(1,2,2)$. D shares $p_{\rm eff}=1$ with B, while E and F share $p_{\rm eff}=-3$ with C. The leading RHN information is $q_N^{\max}$, leaving the full vector unresolved.

The same-sign medians are $2.02\times10^{12}$, $8.64\times10^{14}$ and $3.69\times10^{17}\,$GeV, with ratios $427.7$ and $427.1$. The separate intersections quoted for the opposite-sign sequence, all matrix textures and flavour tables are retained in Appendix~\ref{sec:results}. That appendix also contains the full descriptions of the two figure panels and formal benchmark verdicts.

\begin{figure}[tbp]
\centering
\figureasset{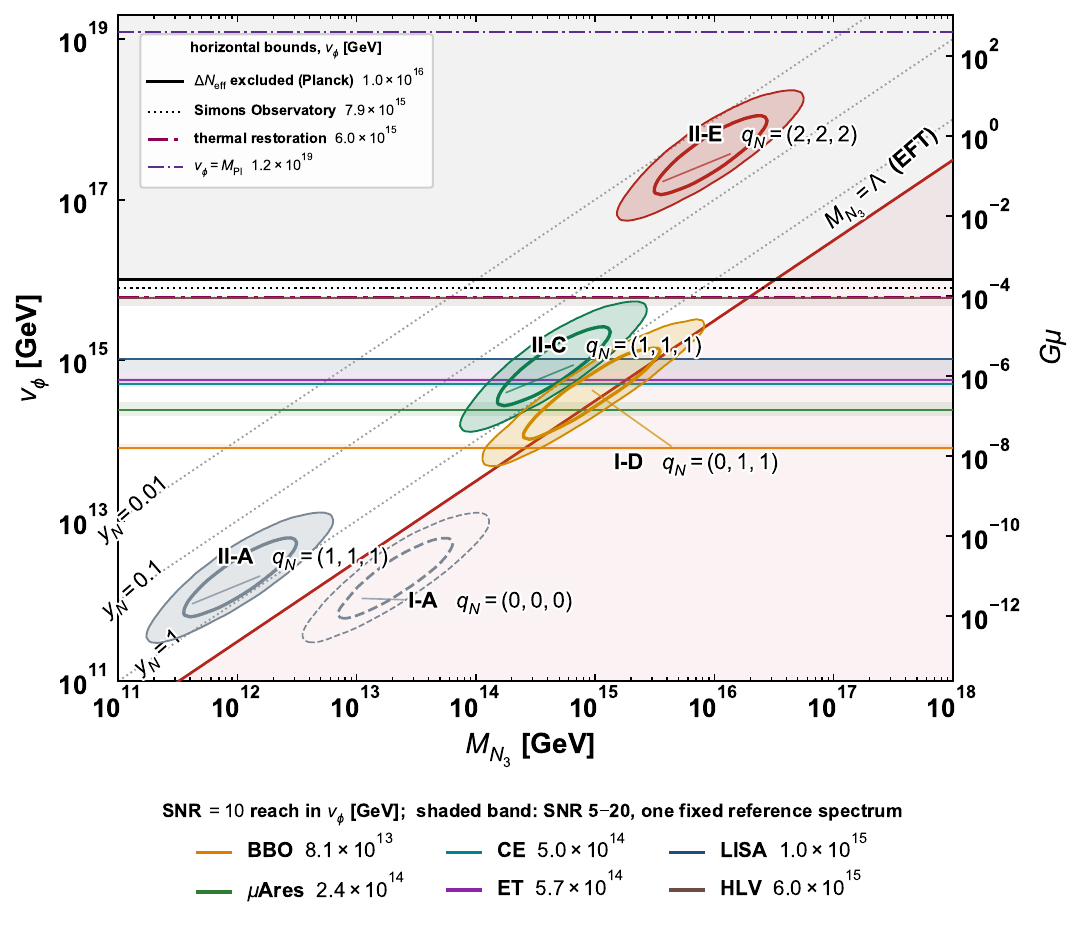}{75mm}
\caption{The heaviest RHN mass and flavour-breaking scale. The contours show the coefficient-dependent class distributions, with the messenger-scale boundary and adopted cosmological and detector comparisons. Equal RHN masses can correspond to different string tensions. The full interpretation and extended caption are given in Appendix~\ref{sec:results}.}\label{fig:rhn}
\end{figure}

The heaviest RHN mass leaves a degeneracy because singular values depend on charges and coefficients. Figure~\ref{fig:rhn} shows the mass-scale map. A fixed mass can correspond to different tensions, while one breaking scale supports different RHN spectra. The EFT requirement gives $M_{N_3}/\vphi<1/(\sqrt2\eps)\simeq3.2$, stronger than the effective-coupling boundary at $4\pi$.

\subsection{Frequency-dependent backgrounds}
\begin{figure}[tbp]
\centering
\figureasset{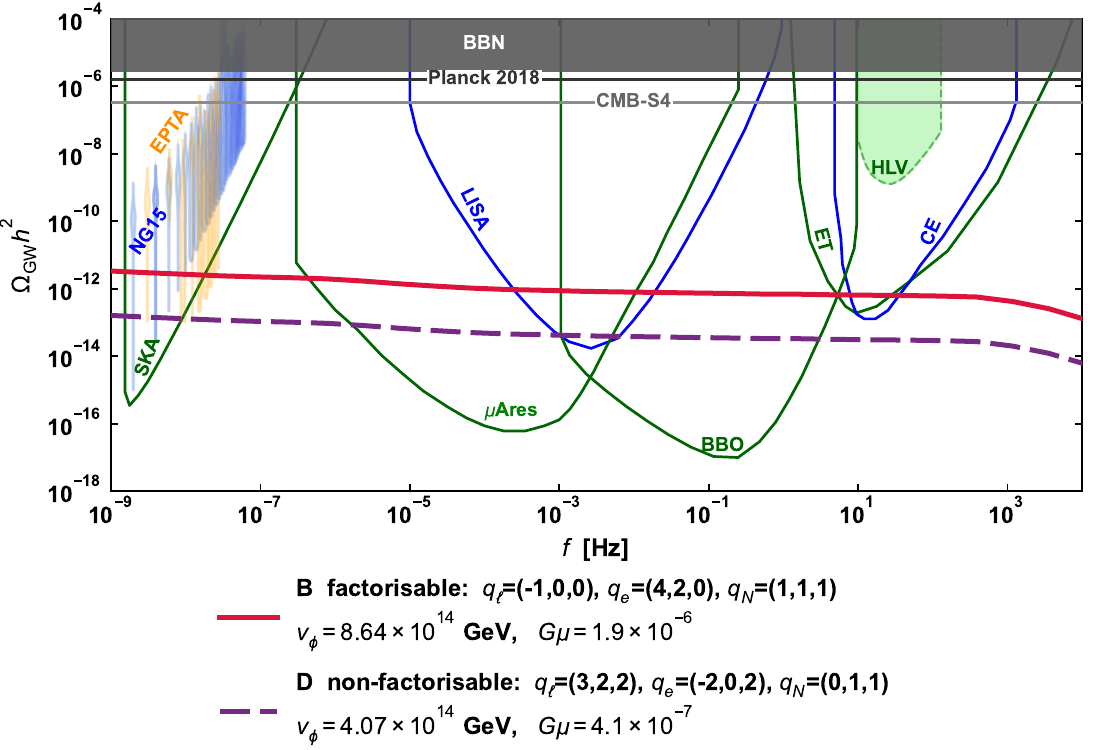}{78mm}
\caption{GW spectra for same-sign model B at $\vphi=8.64\times10^{14}\,$GeV and opposite-sign model D at $\vphi=4.07\times10^{14}\,$GeV. Both have $p_{\rm eff}=1$. Their scale difference arises from order-one coefficients, with roughly an order of magnitude difference in amplitude. Detector curves illustrate the frequency coverage. The extended description is retained in Appendix~\ref{sec:results}.}\label{fig:spectrum}
\end{figure}

Figure~\ref{fig:spectrum} compares same-sign B at $\vphi=8.64\times10^{14}\,$GeV and non-factorisable opposite-sign D at $\vphi=4.07\times10^{14}\,$GeV. Both have $p_{\rm eff}=1$. Their scale ratio of approximately $2.1$ arises from coefficient combinations, giving roughly an order of magnitude amplitude difference, consistent with approximate $\vphi^4$ scaling. Goldstone-dominated lifetimes, loop evolution and the tension logarithm also enter the integrated spectrum.

The scaling network emits over many Hubble times, giving broad signals spanning pulsar timing, space-based, atom-interferometer and terrestrial bands. A consistent signal in separated bands could test the spectral shape. Equal powers give amplitude differences comparable to coefficient variations, leaving the branch unresolved by cosmology alone. Different powers can populate different experimental ranges.

Horizontal bands summarize approximate reach. A class statement needs the full frequency-dependent SNR and posterior weighting. Model D has $P_{\rm BBO}\simeq0.95$ under the adopted assumptions, while the mass-scale plot places it below LISA, ET and CE reach. Appendix~\ref{sec:stats} retains all probability and sampling summaries. A disfavoured median may coexist with an allowed tail.

A measured mass sum supplies a complementary neutrino constraint. The charge plots retain the DESI DR2+CMB comparison $\sum m_\nu<0.064\,$eV at $95\%$ confidence under $\Lambda$CDM~\cite{Rev:DESI2025}. The vertical atmospheric reference is interpreted in normal ordering. The coefficient bands show why selecting a single central realization does not describe the mass and scale distribution of the complete class. Detailed flavour predictions and the median-plus-credible-interval convention are retained with the benchmark tables.

\subsection{Physical domain and uncertainties}
The $p_{\rm eff}=-3$ benchmarks have $\vphi\simeq(1.7$-$3.7)\times10^{17}\,$GeV, corresponding to $(0.07$-$0.15)\mpl$, and large tensions. They illustrate charge scaling outside the adopted thermal-restoration range of $\vphi=6\times10^{15}$ GeV. Their formal dark-radiation comparisons and verdicts are retained in the appendices. Physical interpretations use the restricted domain.

Figure~\ref{fig:priorscan} compares magnitude priors $[1/2,2]$, $[1/3,3]$ and $[1/5,5]$. Different effective powers remain separated, while equal-power classes overlap. Network extrapolation and particle emission give additional uncertainty. The nuisance set includes loop size, GW and Goldstone efficiencies, production normalization, harmonic index and cutoff, core tension and $\xi(\mathcal N)$. A lifetime change requires recomputing the spectrum. Appendix~\ref{sec:robust} retains the complete discussion.

Explicit breaking can give the angular mode a mass and attach walls to strings. Domain-wall number one leads to collapse and ends later emission, while larger numbers require a bias to avoid a stable network~\cite{Preskill:1982cy}. The baseline assumes $m_a\ll H$ over the relevant times. Matter domination, kination or entropy injection changes the redshift weighting or dilutes both components. These require separate histories. RGE thresholds and vacuum stability supply further high-scale conditions, retained in Appendix~\ref{sec:robust}.

\section{Conclusions}\label{main:conclusion}
Global FN strings connect lepton charge textures to cosmological radiation through the flavon breaking scale. Same-sign RHN powers cancel from the full seesaw and leave the leading dependence on doublet charges. On the opposite branch the largest RHN charge survives, with a unit increase raising the inferred scale by $\eps^{-4}$. Two-unit doublet shifts in the same-sign sequence give the same spacing.

The GW and Goldstone predictions constrain an effective seesaw power. Coefficient marginalization determines the range of a charge class, and equal powers across branches remain degenerate. Combining flavour, neutrino, GW and dark-radiation data can restrict charge assignments within these limits. The interpretation assumes the messenger Majorana normalization, zero colour anomaly and a long-lived post-inflationary network. Coefficient and network uncertainties enter the quantitative reach. Complete calculations, benchmark information and qualifications remain in the appendices.

\section{Acknowledgement}
Standard AI models have been used for
comments on the draft, refining parts of the presentation and literature review and writing. AG acknowledges support
from the Royal Society, UK, funding reference: NIF\ R1\ 253963. CMS acknowledges the support of the U.S. National Science Foundation (NSF) Graduate Research Fellowship Program (GRFP) and the Eugene Cota-Robles Fellowship provided by the University of California, Irvine.

\label{main:lastpage}
\clearpage
\appendix
\clearpage
\section{Context and relation to previous work}\label{sec:intro}
The Standard Model (SM) describes gauge interactions with great precision, but leaves the origin of fermion masses and mixing unexplained. The Yukawa matrices contain independent parameters whose hierarchical structure calls for an explanation.  The observed pattern includes charged-fermion masses spanning many orders of magnitude, small quark mixing in the Cabibbo-Kobayashi-Maskawa matrix, large lepton mixing, and the small neutrino masses inferred from oscillation experiments.  Most of the unexplained numerical information in the SM therefore resides in the flavour sector, and neutrino mass already requires physics beyond its minimal field content; broad perspectives on this problem are given in refs.~\cite{Feruglio:2015jfa,Xing:2019vks}.  Here we are interested in whether the symmetry responsible for these hierarchies can be tested experimentally.

A widely studied explanation of the fermion hierarchies is the Froggatt-Nielsen (FN) mechanism~\cite{Froggatt:1978nt,Leurer:1992wg,Leurer:1993gy}.  A horizontal symmetry forbids generic renormalizable Yukawa couplings, while its spontaneous breaking by a flavon field $\phi$ generates effective operators
\begin{equation}
Y^f_{ij}=c^f_{ij}\,\eps^{n^f_{ij}},
\qquad
\eps=\frac{\langle\phi\rangle}{\Lambda}<1,
\end{equation}
where the integer powers $n^f_{ij}$ are determined by flavour charges and the coefficients $c^f_{ij}$ are naturally of order unity.  The powers of the small expansion parameter generate hierarchical Yukawa entries from fundamental couplings of order unity. However, extracting the underlying charges is difficult. Several charge assignments can reproduce the same data once the coefficients are varied. Recent systematic studies illustrate this degeneracy.  A Bayesian scan of quark and lepton FN charges found broad families of viable assignments, including negative charges and sizeable intergenerational charge differences~\cite{Rev:Ibe2024}; a complementary scan of quark-sector FN solutions mapped the viable charge space and its flavour-violating signatures~\cite{Rev:Cornella2023}; complementary work on leptonic FN textures showed that charged-lepton flavour violation and neutrinoless double-beta decay can discriminate among neutrino-mass realizations, but that many textures remain viable after natural coefficient variations~\cite{Rev:Cornella2025}.  This motivates studying observables directly associated with the breaking of the flavour symmetry.

Cosmological gravitational waves provide one possible way to probe this symmetry breaking.  If a global $U(1)_{\rm FN}$ symmetry is restored after inflation and subsequently breaks spontaneously, the Kibble mechanism produces a network of global cosmic strings.  The string tension is set by the same order parameter that controls the flavour expansion, $\mu\sim\pi\vphi^2\ln(L/\delta)$, up to the characteristic infrared logarithm of a global string.  The network loses most of its energy into the associated Nambu-Goldstone mode, contributing to dark radiation, while a subdominant fraction is emitted as gravitational waves.  The resulting background can nevertheless span many decades in frequency, covering the bands of pulsar-timing arrays, space-based interferometers, atom interferometers, and ground-based detectors~\cite{Chang:2019mza,Chang:2021afa}.  The spectral shape is also sensitive to the pre-BBN expansion history, making the signal a probe of both particle physics and cosmic history.  At the same time, field-theory simulations find logarithmic departures from simple scaling and substantial particle emission from global strings and loops~\cite{Gorghetto:2018myk,Gorghetto:2020qws,BaezaBallesteros:2023say}.  We therefore include Goldstone emission in the gravitational-wave calculation and keep track of the uncertainties in the global-string network.

The connection to flavour physics follows from the neutrino sector.  Introducing three right-handed neutrinos (RHNs) yields the type-I seesaw relation
\begin{equation}
m_\nu=-M_D M_N^{-1}M_D^T.
\end{equation}
When the RHN Majorana masses are generated at the FN messenger scale, the measured light-neutrino splittings calibrate a combination of the FN charges, order-one coefficients, and the symmetry-breaking scale.  Primordial gravitational waves have previously been proposed as probes of otherwise inaccessible seesaw physics.  First-order $U(1)_{B-L}$ phase transitions can test the seesaw scale through a phase-transition background~\cite{Okada:2018xdh}; symmetry breaking associated with seesaw and thermal leptogenesis can instead produce cosmic-string signals~\cite{Dror:2019syi}; and a global $U(1)_{B-L}$ realization directly relates a cosmic-string background to the heavy-neutrino scale and viable neutrino data~\cite{Fu:2023nrn}; cosmic-string gravitational waves have also been combined with proton decay to test realistic $SO(10)$ unified models~\cite{Fu:2023mdu}.  These studies show how gravitational waves can constrain high-scale neutrino physics. Their main target is the overall scale of symmetry breaking or the Majorana mass.

The gauged-FN scenario studied in ref.~\cite{Blasi:2024vew} considers local strings produced by spontaneous breaking of the gauged flavour symmetry, and gravitational-wave searches complement low-energy flavour constraints by probing large breaking scales. A gauged flavour symmetry can also protect an accidental Peccei-Quinn symmetry whose axionic and flavonic string networks produce a characteristic gravitational-wave spectrum, together with a type-I seesaw sector~\cite{Rev:Babu2026}. When a global FN symmetry has a colour anomaly, its Goldstone boson is itself the QCD axion, as in the flaxion and axiflavon constructions~\cite{Rev:Ema2016,Rev:Calibbi2016}; gravitational waves from axion/ALP-string networks have been studied in detail in ref.~\cite{Rev:Gorghetto2021}, whose observable-signal examples involve ultralight ALPs rather than a generic QCD axion.  In this work we investigate how much information about the FN charge texture survives in the cosmological signal.  We consider an exact \emph{global} $U(1)_{\rm FN}$, for which the strings have logarithmic tension and dominantly radiate Goldstone bosons.  We follow the family-dependent charges through the full seesaw matrix to determine their effect on the inferred $\vphi$, the dark-radiation abundance, and the stochastic gravitational-wave background.

\subsection{Connection with previous studies}
We first outline how the present calculation relates to earlier studies.
\begin{itemize}
\item Traditional FN studies and recent Bayesian or operator-based scans focus on how charge assignments reproduce masses, mixings, and rare processes~\cite{Froggatt:1978nt,Rev:Ibe2024,Rev:Cornella2023,Rev:Cornella2025}.  Here we also consider the cosmological signal associated with the flavon vacuum expectation value. It supplies information beyond the dimensionless mass ratios and mixing angles.
\item Seesaw gravitational-wave studies based on first-order transitions or $B-L$ strings connect an overall heavy-neutrino scale to a stochastic background~\cite{Okada:2018xdh,Dror:2019syi,Fu:2023nrn}.  We investigate whether FN textures that reproduce the same neutrino mass scale can require parametrically different scales of symmetry breaking.
\item The gauged-FN cosmic-string study of ref.~\cite{Blasi:2024vew} concerns local strings and emphasizes complementarity between flavour bounds and GW searches.  Our global realization necessarily includes efficient Goldstone emission, dark-radiation constraints, a logarithmically evolving tension, and the associated network uncertainties.  These effects change the loop lifetime and hence the relation between $\vphi$ and the observable spectrum.
\item Global-string studies establish the network and radiation framework but do not encode family-dependent flavour textures~\cite{Chang:2019mza,Chang:2021afa,BaezaBallesteros:2023say}.  We apply this framework to the scales inferred from the FN seesaw.
\item Flavour models with a colour-anomalous global or accidental symmetry identify the Goldstone boson with the QCD axion~\cite{Rev:Ema2016,Rev:Calibbi2016,Rev:Babu2026}. The present analysis instead assumes a vanishing colour anomaly (section~\ref{sec:anomaly}), so that the Goldstone boson remains massless and the string network is long lived.
\end{itemize}

The RHN suppression factors can cancel when the light-neutrino mass matrix is constructed.  It is well known that, when all flavour charges have a common sign, the light-neutrino mass matrix is independent of the RHN charges even in the seesaw case~\cite{Rev:Altarelli2002}. Below we derive this cancellation for the full matrix and determine the conditions under which it holds.  For textures in which the RHN charges enter the Dirac and Majorana exponents with the same sign, the RHN-dependent powers cancel exactly at matrix level, leaving the leading light-neutrino texture controlled by lepton-doublet suppressions and order-one coefficient combinations. When the absolute-value prescription of a nonsupersymmetric FN effective theory places the Dirac exponents on the opposite branch, this cancellation fails and the RHN charges can shift the inferred $\vphi$ by several powers of $\eps$.  Because the string tension scales approximately as $\vphi^2$ times a logarithm, an apparently modest discrete charge change can move the predicted cosmological signal across many orders of magnitude.  This allows cosmological observations to constrain classes of charge assignments. The information is limited because the cosmological observables depend on one scale and therefore constrain the effective seesaw power $p_{\rm eff}$ defined in eq.~\eqref{eq:dim}, up to the spread induced by order-one coefficients. Textures from different branches that share $p_{\rm eff}$ are not distinguished by cosmology alone.

We first derive the conditions for RHN cancellation and obtain the leading FN powers in the two branches. For the numerical analysis, we sample complex order-one coefficients in the charged-lepton and Majorana matrices, use Takagi factorization for the masses, and implement the seesaw through a stable linear solve. We then map the distribution of $\vphi$ into global-string tension, Goldstone dark radiation, and a frequency-dependent stochastic gravitational-wave background.  The resulting observable is not simply ``the seesaw scale'' or ``the FN scale''.  It is a cosmological constraint on the effective seesaw power of the lepton charge texture, which in the opposite-sign branch carries information on the RHN charges and in the same-sign branch on the lepton-doublet charges alone, and therefore on which discrete charge classes remain compatible with flavour and cosmological data.

The paper is organized as follows.  Section~\ref{sec:model} defines the global FN theory, charge convention, scalar sector, and consistency conditions, including the colour-anomaly condition.  Section~\ref{sec:flavour} develops the exact seesaw map and the factorisable/non-factorisable classification.  Section~\ref{sec:stats} introduces coefficient marginalization and the flavour likelihood.  Section~\ref{sec:gw} reviews the global-string, Goldstone, and gravitational-wave calculation.  Section~\ref{sec:results} presents the charge-dependent predictions, and section~\ref{sec:robust} discusses theoretical and numerical systematics before the conclusions in section~\ref{sec:conclusion}.
\clearpage
\section{Global Froggatt-Nielsen theory}\label{sec:model}
\subsection{Charge conventions and effective operators}

We denote the $U(1)_{\rm FN}$ charge of a field $X$ by $q_X$ and fix the transformation law
\begin{equation}
X\longrightarrow e^{iq_X\alpha}X,
\qquad
\phi\longrightarrow e^{-i\alpha}\phi,
\label{eq:FN_transformations}
\end{equation}
where $\alpha$ is the global transformation parameter and $q_\phi=-1$.  The Higgs doublet is taken to be neutral, $q_H=0$.  We use four-component notation for the Standard Model fermions and for the right-handed neutrinos.  Thus $Q_i$ and $L_i$ denote the left-handed quark and lepton doublets, while $u_i$, $d_i$, $e_i$, and $N_i$ denote right-handed four-component fields.  Under eq.~\eqref{eq:FN_transformations}, a barred field carries the opposite charge and a charge-conjugated field carries the opposite charge of the original field.  In particular,
\begin{equation}
q_{\overline X}=-q_X,
\qquad
q_{X^c}=-q_X,
\qquad
q_{\overline{X^c}}=q_X.
\label{eq:conjugate_charges}
\end{equation}
We use these charge relations to fix the relative signs in the operators below.

For a bare operator $\mathcal O^f_{ij}$, define the signed integer $n^f_{ij}$ to be its total FN charge before any flavon insertion.  Since $q_\phi=-1$, an insertion of $\phi^{n}$ carries charge $-n$, whereas an insertion of $(\phi^\dagger)^{|n|}$ carries charge $+|n|=-n$ when the signed exponent is negative.  We can combine the two choices by defining
\begin{equation}
\Phi^f_{ij}=
\begin{cases}
\phi, & n^f_{ij}\geq0,\\
\phi^\dagger, & n^f_{ij}<0,
\end{cases}
\qquad
\left(\frac{\Phi^f_{ij}}{\Lambda}\right)^{|n^f_{ij}|}
\longrightarrow
e^{-in^f_{ij}\alpha}
\left(\frac{\Phi^f_{ij}}{\Lambda}\right)^{|n^f_{ij}|}.
\label{eq:Phi_definition}
\end{equation}
The nonsupersymmetric effective Yukawa Lagrangian is then
\begin{align}
-\mathcal L_Y={}&
c^u_{ij}\left(\frac{\Phi^u_{ij}}{\Lambda}\right)^{|n^u_{ij}|}\overline Q_i\widetilde H u_j
+c^d_{ij}\left(\frac{\Phi^d_{ij}}{\Lambda}\right)^{|n^d_{ij}|}\overline Q_i H d_j
+c^e_{ij}\left(\frac{\Phi^e_{ij}}{\Lambda}\right)^{|n^e_{ij}|}\overline L_i H e_j
\notag\\
&+c^D_{ij}\left(\frac{\Phi^D_{ij}}{\Lambda}\right)^{|n^D_{ij}|}\overline L_i\widetilde H N_j
+\frac12c^N_{ij}\Lambda
\left(\frac{\Phi^N_{ij}}{\Lambda}\right)^{|n^N_{ij}|}
\overline{N_i^c}N_j+\mathrm{h.c.},
\label{eq:LY}
\end{align}
where $\widetilde H=i\sigma_2H^*$, $\Lambda$ is the FN messenger scale, and the complex Wilson coefficients satisfy $c^N_{ij}=c^N_{ji}$.  The signed exponents obtained from the bare-operator charges are
\begin{align}
n^u_{ij}&=q_{u_j}-q_{Q_i},
&n^d_{ij}&=q_{d_j}-q_{Q_i},
&n^e_{ij}&=q_{e_j}-q_{L_i},
\notag\\
n^D_{ij}&=q_{N_j}-q_{L_i},
&n^N_{ij}&=q_{N_i}+q_{N_j}.
\label{eq:signed_exponents}
\end{align}
For example, $\overline L_i\widetilde HN_j$ carries charge $-q_{L_i}+q_{N_j}=n^D_{ij}$, while the associated flavon factor in eq.~\eqref{eq:Phi_definition} carries charge $-n^D_{ij}$.  Their product is therefore invariant.  Similarly, $\overline{N_i^c}N_j$ carries charge $q_{N_i}+q_{N_j}=n^N_{ij}$ and is neutralized by the Majorana-sector flavon factor.  The up-quark, down-quark, and charged-lepton operators are checked in exactly the same way:
\begin{align}
q(\overline Q_i\widetilde H u_j)&=-q_{Q_i}+q_{u_j}=n^u_{ij},\\
q(\overline Q_iH d_j)&=-q_{Q_i}+q_{d_j}=n^d_{ij},\\
q(\overline L_iH e_j)&=-q_{L_i}+q_{e_j}=n^e_{ij}.
\end{align}
With these assignments, every term in eq.~\eqref{eq:LY} is exactly invariant under $U(1)_{\rm FN}$.  Only $|n^f_{ij}|$ enters the magnitude of a mass-matrix element.  Therefore reversing the signs of all charges and simultaneously interchanging $\phi\leftrightarrow\phi^\dagger$ leaves all suppression matrices unchanged.  The absolute-value prescription is specific to the nonsupersymmetric effective theory and differs from a holomorphic construction, where one sign of exponent can instead generate a texture zero~\cite{Froggatt:1978nt,Leurer:1992wg,Leurer:1993gy}.

\par We assume that the scale normalizing the RHN masses coincides with the FN messenger scale $\Lambda$. This assumption relates the seesaw to the cosmic-string gravitational-wave (GW) signal. The string tension $\mu$ governs the strength of emitted GW and is proportional to the vacuum expectation value (vev) of the flavon $\langle \phi \rangle$, giving a relationship to the FN parameter $\varepsilon = \dfrac{\langle \phi \rangle}{\Lambda}$. The seesaw then connects the active-neutrino masses to the string signal, as we show below. Importantly, GWs alone do not constrain the quark sector in this setup because it has no direct coupling to $\Lambda$. Sensitivity to the quark charges therefore requires complementary observables, with the important exception of the colour anomaly discussed in section~\ref{sec:anomaly}, which depends only on the quark charges and decides whether the Goldstone boson is the QCD axion.

Identifying the Majorana normalization with $\Lambda$ requires an additional assumption for FN-neutral entries. For entries with $|n^N_{ij}|\geq1$, the Majorana mass arises from the operator $(\Phi^N_{ij})^{|n^N_{ij}|}\overline{N_i^c}N_j/\Lambda^{|n^N_{ij}|-1}$, so its scale is fixed to $\Lambda\eps^{|n^N_{ij}|}$ once the messenger sector is specified. For entries with $n^N_{ij}=0$, the bilinear $\overline{N_i^c}N_j$ is itself $U(1)_{\rm FN}$ invariant and its coefficient is a free bare mass $M_0$, unrelated to $\vphi$ in general. Equation~\eqref{eq:LY} sets $M_0=\Lambda$ by assumption. Charge classes containing $n^N_{ij}=0$ entries, such as $q_N=(0,0,0)$, therefore inherit an additional model dependence: at fixed light-neutrino mass their inferred $\vphi$ scales as $\Lambda/M_0$ and is meaningful only within a UV completion in which the bare Majorana mass is generated at the messenger scale. Classes with all $n^N_{ij}\neq0$ are free of this ambiguity.

\subsection{Scalar sector, masses, and scales}
The most general renormalizable scalar potential consistent with the Standard Model gauge symmetry and an exact global $U(1)_{\rm FN}$ is
\begin{equation}
V(H,\phi)=
-\mu_H^2H^\dagger H+\lambda_H(H^\dagger H)^2
-\mu_\phi^2|\phi|^2+\lambda_\phi|\phi|^4
+\lambda_{H\phi}H^\dagger H|\phi|^2.\, \text{\footnotemark}
\label{eq:V}
\end{equation}
\footnotetext{The renormalizable potential has a continuous global $U(1)_{\rm FN}$ symmetry rather than an independent accidental $\mathbb Z_2$.  Spontaneous breaking of this continuous symmetry gives a vacuum manifold $S^1$ and therefore produces global strings, not ordinary domain walls.  A higher-dimensional operator $\Delta V=\kappa_n\phi^n/M_{\rm Pl}^{n-4}+\mathrm{h.c.}$ explicitly breaks $U(1)_{\rm FN}$ to a residual discrete subgroup and generates an angular potential for $a$.  It can consequently attach domain walls to the strings.  For domain-wall number $N_{\rm DW}=1$ the walls pull the strings together and the network collapses, truncating the SGWB; for $N_{\rm DW}>1$ the network is stable in the absence of an additional bias and is generally cosmologically problematic.  The long-lived global-string calculation used below therefore applies when the explicit breaking is negligible during the relevant emission era, equivalently $m_a\ll H$, or when the subsequent string-wall collapse is treated separately~\cite{Preskill:1982cy}.}
The parameters $\mu_H$ and $\mu_\phi$ have mass dimension one, while $\lambda_H$, $\lambda_\phi$, and $\lambda_{H\phi}$ are dimensionless.  We write the vacuum expectation values as
\begin{equation}
\langle H\rangle=\frac{1}{\sqrt2}\begin{pmatrix}0\\v\end{pmatrix},
\qquad
\langle\phi\rangle=\frac{\vphi}{\sqrt2}.
\label{eq:vevs}
\end{equation}
Substituting these vacuum expectation values into eq.~\eqref{eq:V} gives
\begin{equation}
V(v,\vphi)=
-\frac12\mu_H^2v^2+\frac14\lambda_Hv^4
-\frac12\mu_\phi^2\vphi^2+\frac14\lambda_\phi\vphi^4
+\frac14\lambda_{H\phi}v^2\vphi^2.
\end{equation}
For a stationary point with $v\neq0$ and $\vphi\neq0$, the exact tree-level minimization conditions are
\begin{align}
\mu_H^2&=\lambda_Hv^2+\frac12\lambda_{H\phi}\vphi^2,
\label{eq:min_H}\\
\mu_\phi^2&=\lambda_\phi\vphi^2+\frac12\lambda_{H\phi}v^2.
\label{eq:min_phi}
\end{align}
Equivalently, provided $4\lambda_H\lambda_\phi-\lambda_{H\phi}^2\neq0$, we obtain the nonzero solution
\begin{align}
v^2&=\frac{2(2\lambda_\phi\mu_H^2-\lambda_{H\phi}\mu_\phi^2)}
{4\lambda_H\lambda_\phi-\lambda_{H\phi}^2},\\
\vphi^2&=\frac{2(2\lambda_H\mu_\phi^2-\lambda_{H\phi}\mu_H^2)}
{4\lambda_H\lambda_\phi-\lambda_{H\phi}^2}.
\label{eq:vev_solution}
\end{align}
The numerators and denominator in eq.~\eqref{eq:vev_solution} must have signs giving $v^2>0$ and $\vphi^2>0$.  The quartic potential is bounded from below when
\begin{equation}
\lambda_H>0,
\qquad
\lambda_\phi>0,
\qquad
\lambda_{H\phi}>-2\sqrt{\lambda_H\lambda_\phi}.
\label{eq:BFB}
\end{equation}
For the mixed stationary point to be a local minimum, the CP-even Hessian must additionally have positive determinant, which at tree level requires
\begin{equation}
4\lambda_H\lambda_\phi-\lambda_{H\phi}^2>0.
\label{eq:local_minimum}
\end{equation}
The two conditions test different properties of the potential. Equation~\eqref{eq:BFB} controls arbitrarily large field values, whereas eq.~\eqref{eq:local_minimum} controls fluctuations around the chosen mixed vacuum.

Expanding around this vacuum, we write
\begin{equation}
H=\frac{1}{\sqrt2}\begin{pmatrix}0\\v+h\end{pmatrix},
\qquad
\phi(x)=\frac{\vphi+\sigma(x)}{\sqrt2}
\exp\!\left[\frac{ia(x)}{\vphi}\right].
\label{eq:polar}
\end{equation}
The angular field $a$ is exactly massless when the global symmetry is exact.  Using the minimization conditions, the CP-even mass matrix in the basis $(h,\sigma)$ is
\begin{equation}
\mathcal M_{h\sigma}^2=
\begin{pmatrix}
2\lambda_Hv^2 & \lambda_{H\phi}v\vphi\\
\lambda_{H\phi}v\vphi & 2\lambda_\phi\vphi^2
\end{pmatrix}.
\label{eq:scalar_mass_matrix}
\end{equation}
Its exact eigenvalues are
\begin{equation}
m_{1,2}^2=
\lambda_Hv^2+\lambda_\phi\vphi^2
\mp
\sqrt{(\lambda_Hv^2-\lambda_\phi\vphi^2)^2
+\lambda_{H\phi}^2v^2\vphi^2}.
\label{eq:scalar_eigenvalues}
\end{equation}
The mixing angle $\theta_{h\sigma}$ satisfies
\begin{equation}
\tan 2\theta_{h\sigma}=
\frac{2\lambda_{H\phi}v\vphi}
{2\lambda_\phi\vphi^2-2\lambda_Hv^2}.
\label{eq:scalar_mixing}
\end{equation}
In the decoupling regime $\vphi\gg v$ and $|\lambda_{H\phi}|v\ll2\lambda_\phi\vphi$, the mostly-flavon radial eigenvalue reduces to
\begin{equation}
m_\sigma^2=2\lambda_\phi\vphi^2
\left[1+\mathcal O\!\left(
\frac{\lambda_{H\phi}^2v^2}{\lambda_\phi^2\vphi^2}
\right)\right],
\label{eq:radial_decoupling}
\end{equation}
while $m_a=0$.  The global-string radial core width is therefore $\delta\simeq m_\sigma^{-1}$ in this limit~\cite{Vilenkin:1981kz}.

We define
\begin{equation}
\eps=\frac{\langle\phi\rangle}{\Lambda}
=\frac{\vphi}{\sqrt2\Lambda},
\qquad
\Lambda=\frac{\vphi}{\sqrt2\eps},
\qquad
\eps=0.22.
\label{eq:eps}
\end{equation}
After electroweak and FN breaking, the mass matrices are
\begin{align}
(M_f)_{ij}&=v_Hc^f_{ij}\eps^{|n^f_{ij}|},
\qquad f=u,d,e,D,
\qquad v_H\equiv\frac{v}{\sqrt2}\simeq174\,\mathrm{GeV},
\label{eq:Dirac_masses}\\
(M_N)_{ij}&=\Lambda c^N_{ij}\eps^{|n^N_{ij}|}
=\frac{\vphi}{\sqrt2}c^N_{ij}\eps^{|n^N_{ij}|-1}.
\label{eq:masses}
\end{align}
Thus $\Lambda$, $\vphi$, and the physical RHN Takagi eigenvalues are distinct scales.  For $|n^N|=0$, a typical entry is $\vphi/(\sqrt2\eps)\simeq3.21\vphi$, whereas for $|n^N|=2$ it is $\vphi\eps/\sqrt2\simeq0.156\vphi$, before coefficient and matrix-eigenvalue effects.

\subsection{Analytical consistency conditions}

The FN expansion requires $\eps<1$ and all dynamically relevant masses and momenta to lie below the messenger scale $\Lambda$.  A conservative point-by-point implementation imposes $M_{N_i}<\Lambda$ for each RHN Takagi singular value and $m_\sigma<\Lambda$ for the radial scalar.  In the decoupling limit of eq.~\eqref{eq:radial_decoupling}, the latter condition gives
\begin{equation}
\sqrt{2\lambda_\phi}\,\vphi<\frac{\vphi}{\sqrt2\eps}
\quad\Longrightarrow\quad
\lambda_\phi<\frac{1}{4\eps^2}\simeq5.17.
\label{eq:EFT_radial_bound}
\end{equation}
Equation~\eqref{eq:EFT_radial_bound} is an EFT hierarchy condition, not a perturbative-unitarity bound.  Perturbative unitarity and renormalization-group stability provide separate restrictions on the scalar quartics.  The vacuum must also obey eqs.~\eqref{eq:BFB} and \eqref{eq:local_minimum}.

For the cosmological calculation, we assume restoration of $U(1)_{\rm FN}$ after inflation, followed by a thermal phase transition. The finite-temperature curvature at the origin is approximately
\begin{equation}
 m_{\phi,\rm eff}^2(T)\simeq-\mu_\phi^2+c_TT^2,
 \qquad
 T_c\simeq\frac{\mu_\phi}{\sqrt{c_T}}
 \simeq\sqrt{\frac{\lambda_\phi}{c_T}}\,\vphi,
 \label{eq:Tc}
\end{equation}
where $c_T>0$ receives contributions from the scalar, Yukawa, portal, and messenger interactions in the thermal bath.  Thermal restoration requires the maximum plasma temperature after inflation to satisfy $T_{\rm max}>T_c$.  The maximum temperature can exceed the conventional reheating temperature during perturbative reheating, so $T_{\rm RH}<T_c$ does not by itself exclude restoration; the relevant condition is instead whether $T_{\rm max}$ exceeds $T_c$ and whether the fields that generate $c_T$ are populated.  We adopt the standard radiation-dominated history after reheating and assume $T_{\rm max}>T_c$, so the symmetry later breaks as the plasma cools through $T_c$ and the Kibble mechanism forms a global-string network~\cite{Chang:2019mza,Chang:2021afa}.  If $T_{\rm max}<T_c$, or if inflation occurs after FN breaking and no later restoration takes place, any pre-existing network is diluted and the SGWB and Goldstone dark-radiation predictions derived below are absent.  An early matter-dominated era, kination, or late entropy injection after formation would instead modify the frequency-redshift relation and dilute or reshape both components; such histories must be analysed as separate cosmological hypotheses rather than absorbed into the standard-network uncertainty band~\cite{Chang:2021afa}.

The requirement $T_{\rm max}>T_c$ also restricts the values of $\vphi$ for which the network can form. The BICEP/Keck bound on the tensor-to-scalar ratio, $r<0.036$~\cite{Rev:BICEPKeck2021}, implies $H_{\rm inf}\lesssim5\times10^{13}\,$GeV. Even for instantaneous reheating into $g_*=106.75$ degrees of freedom, the plasma temperature then obeys $T_{\rm max}\lesssim(90/\pi^2g_*)^{1/4}(H_{\rm inf}\mpl)^{1/2}\simeq6\times10^{15}\,$GeV. With eq.~\eqref{eq:Tc}, thermal restoration therefore requires $\sqrt{\lambda_\phi/c_T}\,\vphi\lesssim6\times10^{15}\,$GeV, where we take $c_T=\lambda_{\phi}=\frac{1}{4}$ for simplicity since the ratio between the two is assumed to be $\mathcal{O}(1)$, it is to be understood that this is dependent on choices of both $\lambda_{\phi}$ and $c_T$ and depends entirely on the thermal parameters. Benchmarks with $\vphi\gtrsim10^{16}\,$GeV cannot form a post-inflationary network by thermal restoration, for the adopted thermal parameters and inflationary assumptions, and are shown below only to illustrate the charge scaling; non-thermal restoration during preheating would require a separate treatment.

\subsection{Colour anomaly and the nature of the Goldstone boson}\label{sec:anomaly}
A global $U(1)_{\rm FN}$ under which the quarks carry family-dependent charges is generically anomalous with respect to QCD. Under eq.~\eqref{eq:FN_transformations} with parameter $\alpha$, the QCD vacuum angle shifts by $\mathcal A\,\alpha$, with
\begin{equation}
\mathcal A=\sum_{i=1}^3\left(2q_{Q_i}-q_{u_i}-q_{d_i}\right)
=-\sum_{i=1}^3\left(n^u_{ii}+n^d_{ii}\right),
\label{eq:colour_anomaly}
\end{equation}
where the second form uses eq.~\eqref{eq:signed_exponents}. The sum of signed diagonal exponents equals the signed FN charge of $\det(Y_uY_d)$, since every permutation contributes the same signed sum. If $\mathcal A\neq0$, the angular mode $a$ couples to $G\widetilde G$ and is the QCD axion, as in the flaxion and axiflavon constructions~\cite{Rev:Ema2016,Rev:Calibbi2016}, with decay constant $f_a=\vphi/|\mathcal A|$ and domain-wall number $N_{\rm DW}=|\mathcal A|$. The cosmology then differs qualitatively from the long-lived global-string network assumed in this paper. The axion mass switches on near the QCD epoch, domain walls attach to the strings, and the network either collapses ($N_{\rm DW}=1$), which terminates gravitational-wave emission and removes the contribution of later epochs that dominates the spectrum at the lowest, pulsar-timing frequencies, or is stable and cosmologically excluded unless a bias is introduced ($N_{\rm DW}>1$)~\cite{Preskill:1982cy}. In addition, the axion abundance produced by a post-inflationary string network implies a lower bound on the axion mass~\cite{Gorghetto:2020qws}, that is an upper bound on $f_a$ far below the scales $\vphi\gtrsim10^{12}\,$GeV relevant here, which would therefore overproduce dark matter unless it is subsequently diluted. Gravitational waves from such axion-string networks are discussed in refs.~\cite{Rev:Gorghetto2021,Rev:Babu2026}.

In the following we take $\mathcal A=0$. In a holomorphic construction with nonnegative exponents, $|\mathcal A|$ equals the total power of $\eps$ in $\det(Y_uY_d)$, which is large because the quark masses are hierarchical, so $\mathcal A=0$ is impossible. In the nonsupersymmetric construction of eq.~\eqref{eq:LY} the magnitudes of the Yukawa entries depend on $|n^{u,d}_{ij}|$, while $\mathcal A$ depends on the signed exponents. Hence $\mathcal A=0$ can be reconciled with the quark hierarchies only if diagonal quark exponents of both signs appear. Alternatively, the quarks can be taken to be $U(1)_{\rm FN}$ neutral, in which case $\eps$ is no longer tied to the Cabibbo angle. The lepton-sector results below do not depend on which of these options is realized, but the cosmological predictions hold only if one of them is, so we take $\mathcal A=0$.

\clearpage
\section{Seesaw map and texture classification}\label{sec:flavour}
\subsection{Exact matrix treatment}
The type I seesaw follows by integrating out RHNs much heavier than the electroweak scale~\cite{Minkowski:1977sc,Rev:Yanagida1979,Rev:GellMann1979,Rev:Glashow1980,Rev:Mohapatra1980}; FN-controlled Dirac and Majorana matrices in the seesaw context were studied explicitly in ref.~\cite{Rev:Kamikado2008}, and the independence of the light-neutrino matrix from same-sign RHN charges was noted in ref.~\cite{Rev:Altarelli2002}. At tree level,
\begin{equation}
m_\nu=-M_DM_N^{-1}M_D^T.\label{eq:seesaw}
\end{equation}
We retain the conventional minus sign, which has no effect on the physical neutrino masses. Since $M_N$ is complex symmetric, the physical RHN masses are obtained by a Takagi factorization $U_N^TM_NU_N=\widehat M_N$, where $\widehat M_N=\mathrm{diag}(M_{N_1},M_{N_2},M_{N_3})$ contains nonnegative singular values. Likewise $U_\nu^Tm_\nu U_\nu=\widehat m_\nu$. The charged-lepton matrix is diagonalized biunitarily, $U_{eL}^\dagger M_eU_{eR}=\widehat M_e$, and the observable mixing matrix is $U_{\rm PMNS}=U_{eL}^\dagger U_\nu$. The charged-lepton rotation must therefore be included. The coefficient ratios and phases allow the mixing angles to vary continuously even for fixed integer exponents.

\par We use Takagi factorization for both the RHN and active-neutrino masses. To implement the seesaw numerically, we solve the following linear system with pivoting, \begin{equation}
\label{eq:pivot}
    M_NX=M_D^T
    \end{equation}
    and then construct the active-neutrino mass matrix from its solution,
    \begin{equation}
    \label{eq:activenu}
    m_{\nu}=-M_DX
    \end{equation}
which implements the seesaw relation.
Before performing this calculation, we verify the symmetry of the RHN mass matrix by defining the residual \begin{equation}
    \delta_{N}^{\text{sym}}\equiv\frac{\|M_N-M_N^T\|}{\|M_N\|}
\end{equation}
and enforce $\delta_{N}^{\text{sym}}=0$ up to machine precision. In our analysis we only include models with $\delta_{N}^{\text{sym}}<10^{-10}$.
We also verify the Takagi reconstruction and confirm that the pivoted solution satisfies eq.~\ref{eq:pivot}. The corresponding residuals are 
\begin{align}
    \delta_N^{\rm Takagi}&= \frac{\|M_N-U^*_N\widehat{M}U^{\dagger}_N \|}{\|M_N\|}<10^{-10} \\
    \delta_{\rm solve}&=
\frac{\|M_NX-M_D^T\|}
{\|M_N\|\|X\|+\|M_D^T\|}<10^{-12}
\end{align}
The analogous residuals for the active-neutrino matrix are 
\begin{align}
    \delta_\nu^{\rm Takagi}&=
\frac{\|m_\nu-U_\nu^*\widehat m_\nu U_\nu^\dagger\|}
{\|m_\nu\|}<10^{-10}\\
\delta_\nu^{\rm sym}&=
\frac{\|m_\nu-m_\nu^T\|}{\|m_\nu\|}<10^{-10}\,.
\end{align}
To monitor numerical conditioning, we define $\kappa_2(M_N)=\frac{M_3}{M_1}$ to keep track of charge assignments that give highly singular values. We use the following ranges to characterize the numerical conditioning. 
\begin{align}
    \kappa_2(M_N)&<10^8 &&\text{well conditioned},\\
10^8\leq\kappa_2(M_N)&<10^{12} &&\text{potentially tuned},\\
\kappa_2(M_N)&\geq10^{12} &&\text{numerically delicate in double precision}
\end{align}
The largest value encountered in our scan is $\kappa_2(M_N)\sim10^{5.23}$ which indicates that the retained matrices are well conditioned.
To understand the charge dependence, we first estimate the leading powers using eqs.~\eqref{eq:Dirac_masses} and \eqref{eq:masses}.  Let $n_D$ and $n_N$ denote effective nonnegative FN powers controlling one characteristic Dirac singular value and one characteristic Majorana singular value, and let $c_D^{\rm eff}$ and $c_N^{\rm eff}$ denote the corresponding dimensionless combinations of order-one coefficients.  Then
\begin{equation}
m_D^{\rm typ}\simeq v_Hc_D^{\rm eff}\eps^{n_D},
\qquad
M_N^{\rm typ}\simeq
\frac{\vphi}{\sqrt2}c_N^{\rm eff}\eps^{n_N-1}.
\label{eq:typical_scales}
\end{equation}
For a single dominant seesaw direction, the induced light-neutrino scale is
\begin{align}
m_\nu^{\rm typ}
&\simeq
\frac{(m_D^{\rm typ})^2}{M_N^{\rm typ}}
\simeq
\frac{\sqrt2v_H^2}{\vphi}
\frac{(c_D^{\rm eff})^2}{c_N^{\rm eff}}
\eps^{2n_D-n_N+1}
\notag\\
&\equiv
\frac{\sqrt2v_H^2}{\vphi}
C_{\rm eff}\eps^{p_{\rm eff}},
\qquad
p_{\rm eff}\equiv2n_D-n_N+1,
\qquad
C_{\rm eff}\equiv\frac{(c_D^{\rm eff})^2}{c_N^{\rm eff}}.
\label{eq:dim}
\end{align}
Solving for the symmetry-breaking scale gives
\begin{equation}
\vphi\simeq
\frac{\sqrt2v_H^2}{m_\nu^{\rm typ}}
C_{\rm eff}\eps^{p_{\rm eff}}.
\label{eq:vphi_leading}
\end{equation}
The factor $\sqrt2$ follows from the convention $\langle\phi\rangle=\vphi/\sqrt2$.  Because the estimate is intended to identify FN powers rather than predict an exact normalization, it is useful to quote both the convention-exact prefactor and the reduced estimate obtained by dropping order one factors, including $\sqrt2$ and $C_{\rm eff}$.  For $v_H=174\,\mathrm{GeV}$ and $m_\nu^{\rm typ}=0.05\,\mathrm{eV}$,
\begin{equation}
\frac{v_H^2}{m_\nu^{\rm typ}}
\simeq6.06\times10^{14}\,\mathrm{GeV},
\qquad
\frac{\sqrt2v_H^2}{m_\nu^{\rm typ}}
\simeq8.57\times10^{14}\,\mathrm{GeV}.
\label{eq:seesaw_prefactors}
\end{equation}
With $C_{\rm eff}=1$ and omitting the convention-dependent $\sqrt2$ for a pure power-counting comparison, $p_{\rm eff}=0,2,4,6$ correspond to
\begin{equation}
\vphi\simeq
6.06\times10^{14},\quad
2.93\times10^{13},\quad
1.42\times10^{12},\quad
6.88\times10^{10}\ \mathrm{GeV},
\label{eq:power_examples}
\end{equation}
respectively.  A shift $p_{\rm eff}\to p_{\rm eff}+1$ multiplies the inferred scale by $\eps=0.22$, while a shift by two or four powers multiplies it by $\eps^2=0.0484$ or $\eps^4=2.34\times10^{-3}$.  The powers of the expansion parameter therefore allow small changes in the charges to move $\vphi$ across several cosmological sensitivity bands.

Equation~\eqref{eq:dim} is only a one-direction estimate.  For a full three-family matrix, the effective exponent is determined by the leading powers of the cofactors and determinant of $M_N$, and $C_{\rm eff}$ can contain cancellations or enhancements.  Therefore all numerical results must use the exact linear solve $M_NX=M_D^T$ rather than eq.~\eqref{eq:dim}.  We use the leading estimate to interpret the scaling found in the full calculation.

\subsection{Factorisable RHN-cancelling regime}

We now derive the cancellation of RHN powers at the matrix level. For this purpose, define the nonnegative exponent matrices
\begin{equation}
\mathsf D_{ik}\equiv|n^D_{ik}|,
\qquad
\mathsf N_{kl}\equiv|n^N_{kl}|.
\label{eq:exponent_matrices}
\end{equation}
The Dirac exponent matrix is additively factorisable if there exist real vectors $b_i$ and $a_k$ such that
\begin{equation}
\mathsf D_{ik}=b_i+a_k.
\label{eq:Dirac_factor_condition}
\end{equation}
For a finite matrix, eq.~\eqref{eq:Dirac_factor_condition} holds if and only if all additive rectangular minors vanish:
\begin{equation}
\mathsf D_{ik}+\mathsf D_{jl}-\mathsf D_{il}-\mathsf D_{jk}=0
\qquad
\text{for all } i,j,k,l.
\label{eq:additive_minors}
\end{equation}
Necessity follows immediately by substituting $\mathsf D_{ik}=b_i+a_k$.  For sufficiency, choose reference indices $i_0$ and $k_0$, define $b_i=\mathsf D_{ik_0}-\mathsf D_{i_0k_0}$ and $a_k=\mathsf D_{i_0k}$, and use eq.~\eqref{eq:additive_minors} to recover $\mathsf D_{ik}=b_i+a_k$.  A common constant may be shifted between the two vectors, $b_i\to b_i+c$ and $a_k\to a_k-c$, without changing $\mathsf D$.  This freedom can be used to select a convenient representative; nonnegativity of the auxiliary factors is not required for the algebraic cancellation, although every physical matrix entry retains the original nonnegative exponent $\mathsf D_{ik}$.

The Majorana exponent matrix must factorise with the same RHN vector:
\begin{equation}
\mathsf N_{kl}=a_k+a_l.
\label{eq:Majorana_factor_condition}
\end{equation}
To test this condition, we set $a_k=\mathsf N_{kk}/2$ and verify every off-diagonal element.  The cancellation regime requires that a choice of the constant shift in the Dirac decomposition makes the $a_k$ inferred from eq.~\eqref{eq:Dirac_factor_condition} identical to the $a_k$ inferred from eq.~\eqref{eq:Majorana_factor_condition}.  Since the original charges are integers, the exponent matrices are integer valued, although the auxiliary factors $a_k$ and $b_i$ may be half-integers at the level of matrix factorisation.  The diagonal suppression matrices remain well defined because $\eps^{a_k}$ is positive for real $a_k$.

Define
\begin{equation}
D_L=\operatorname{diag}(\eps^{b_1},\eps^{b_2},\eps^{b_3}),
\qquad
D_N=\operatorname{diag}(\eps^{a_1},\eps^{a_2},\eps^{a_3}).
\label{eq:DL_DN}
\end{equation}
Equations~\eqref{eq:Dirac_factor_condition} and \eqref{eq:Majorana_factor_condition} imply
\begin{equation}
M_D=v_HD_LC_DD_N,
\qquad
M_N=\frac{\vphi}{\sqrt2\eps}D_NC_ND_N.
\label{eq:fac}
\end{equation}
Provided $C_N$ is nonsingular,
\begin{equation}
M_N^{-1}=\frac{\sqrt2\eps}{\vphi}
D_N^{-1}C_N^{-1}D_N^{-1}.
\label{eq:factor_inverse}
\end{equation}
Substituting these vacuum expectation values into the exact seesaw relation yields
\begin{align}
m_\nu
&=-M_DM_N^{-1}M_D^T
\notag\\
&=-\frac{\sqrt2v_H^2\eps}{\vphi}
D_LC_D
\underbrace{D_ND_N^{-1}}_{\mathbb 1}
C_N^{-1}
\underbrace{D_N^{-1}D_N}_{\mathbb {1}}
C_D^TD_L
\notag\\
&=-\frac{\sqrt2v_H^2\eps}{\vphi}
D_LC_DC_N^{-1}C_D^TD_L.
\label{eq:cancel}
\end{align}
All RHN suppression factors in $D_N$ cancel exactly. This holds without requiring $M_N$ or $C_N$ to be diagonal.  For the individual entries this gives
\begin{equation}
(m_\nu)_{ij}=
-\frac{\sqrt2v_H^2\eps}{\vphi}
\eps^{b_i+b_j}
\left(C_DC_N^{-1}C_D^T\right)_{ij}.
\label{eq:factor_entries}
\end{equation}
The leading FN scaling is therefore
\begin{equation}
(m_\nu)_{ij}\sim
\frac{v_H^2}{\vphi}
\eps^{b_i+b_j+1}\times\mathcal O(1),
\label{eq:factor_scaling}
\end{equation}
where the omitted normalization includes $\sqrt2$ and the coefficient combination in eq.~\eqref{eq:factor_entries}.  Physically, each Dirac vertex supplies one RHN wave-function suppression, while the Majorana propagator supplies the inverse of two such suppressions.  The two external Dirac suppressions are therefore removed by the RHN factors in the propagator.

The cancellation removes the FN powers associated with the RHN fields.  It does not remove dependence on the complex matrix $C_N^{-1}$, and it does not imply that the RHN masses themselves are charge independent.  In addition, if $C_N$ is singular or nearly singular, the inverse is undefined or strongly enhanced and the nominal FN power counting can fail.  We identify these points by monitoring the smallest singular value and condition number of $M_N$ rather than interpreted as ordinary representatives of the factorisable class.

For a common lepton-doublet suppression $b_i=b$, eq.~\eqref{eq:factor_scaling} gives
\begin{equation}
m_\nu\sim
\frac{v_H^2}{\vphi}\eps^{2b+1}.
\label{eq:common_b_scaling}
\end{equation}
At fixed light-neutrino mass, shifting $b\to b+1$ therefore changes the inferred scale according to
\begin{equation}
\vphi(b+1)=\eps^2\vphi(b).
\label{eq:factor_geometric_ratio}
\end{equation}
For $\eps=0.22$, this ratio is $\eps^2=0.0484$, or equivalently neighbouring scales ordered from lower to higher suppression differ by $\eps^{-2}=20.66$.  Neighbouring benchmarks in section~\ref{sec:results} differ by two units of $b$, so their scales differ by $\eps^{-4}$ rather than $\eps^{-2}$ (table~\ref{tab:branches}).

\subsection{Same-sign and opposite-sign branches}\label{sec:branches}
The shift freedom $b_i\to b_i+c$, $a_k\to a_k-c$ implies that factorisability in the sense of eqs.~\eqref{eq:Dirac_factor_condition} and \eqref{eq:Majorana_factor_condition} is necessary, but not sufficient, for the light-neutrino matrix to be independent of the RHN charges. When the RHN charges are universal, $a_k$ is a constant and can always be matched between the two decompositions. The cancellation of $D_N$ in eq.~\eqref{eq:cancel} is then formal, because the RHN charge reappears in $b_i$. The physically relevant criterion is the branch on which the absolute values in eq.~\eqref{eq:exponent_matrices} are resolved. For definiteness take $q_{N_k}\geq0$, so that $\mathsf N_{kl}=q_{N_k}+q_{N_l}$.

\emph{Same-sign branch.} If $n^D_{ik}=q_{N_k}-q_{L_i}\geq0$ for all $i,k$, then $\mathsf D_{ik}=-q_{L_i}+q_{N_k}$, so $a_k=q_{N_k}$ and $b_i=-q_{L_i}$ in both decompositions. Equation~\eqref{eq:factor_scaling} gives
\begin{equation}
(m_\nu)_{ij}\sim\frac{v_H^2}{\vphi}\,\eps^{\,1-q_{L_i}-q_{L_j}},
\label{eq:branch_same}
\end{equation}
independent of the RHN charges, in agreement with the observation of ref.~\cite{Rev:Altarelli2002} for charges of a common sign. At fixed light-neutrino mass, a unit increase of the common lepton-doublet charge raises the inferred scale by $\eps^{-2}$.

\emph{Opposite-sign branch.} If $n^D_{ik}\leq0$ for all $i,k$, then $\mathsf D_{ik}=q_{L_i}-q_{N_k}$. The Dirac decomposition now carries the RHN vector $-q_{N_k}$, while the Majorana decomposition carries $+q_{N_k}$. Writing $\widetilde D_L=\operatorname{diag}(\eps^{q_{L_i}})$ and $D_N=\operatorname{diag}(\eps^{q_{N_k}})$, one has $M_D=v_H\widetilde D_LC_DD_N^{-1}$ and $M_N=(\vphi/\sqrt2\eps)D_NC_ND_N$, so that
\begin{equation}
m_\nu=-\frac{\sqrt2v_H^2\eps}{\vphi}\,
\widetilde D_LC_D\,D_N^{-2}C_N^{-1}D_N^{-2}\,C_D^T\widetilde D_L .
\label{eq:branch_opp_matrix}
\end{equation}
The RHN suppressions now compound instead of cancelling. For generic $C_N$ the sum over RHN indices is dominated by the RHN with the largest charge $q_N^{\max}$, which is the lightest RHN, and
\begin{equation}
(m_\nu)_{ij}\sim\frac{v_H^2}{\vphi}\,\eps^{\,1+q_{L_i}+q_{L_j}-4q_N^{\max}}.
\label{eq:branch_opp}
\end{equation}
At fixed light-neutrino mass, a unit increase of $q_N^{\max}$ therefore raises the inferred scale by $\eps^{-4}=426.9$, whether or not the RHN charges are universal. For universal $q_N$ the texture is formally factorisable with $b_i=q_{L_i}-2q_N$, and eq.~\eqref{eq:factor_scaling} reproduces eq.~\eqref{eq:branch_opp}. Entries with $n^D_{ik}=0$ belong to both branches, and the two expressions coincide on that boundary.

\emph{Mixed branches.} If $n^D_{ik}$ takes both signs, or if the RHN charges themselves have both signs, neither closed form applies. The indicator in eq.~\eqref{eq:pijkl} then identifies candidate RHN-charge dependence, and the exact matrix solution of eqs.~\eqref{eq:pivot} and \eqref{eq:activenu} is required.

Table~\ref{tab:branches} applies eqs.~\eqref{eq:branch_same} and \eqref{eq:branch_opp} to the benchmarks displayed in section~\ref{sec:results}. The leading exponent $p_{\rm eff}$ refers to the $(2,3)$ block, which controls $m_3$. The residual factor $C_{\rm eff}$ is defined by eq.~\eqref{eq:vphi_leading} with $m_\nu^{\rm typ}=0.05\,$eV, using the numerical medians quoted in section~\ref{sec:results}. All nine benchmarks give $C_{\rm eff}$ between $2$ and $5$, which confirms that the leading powers are correctly identified. Two conclusions follow directly. First, every displayed sequence, including the same-sign sequence of figure~\ref{fig:ql}, is spaced by $\eps^{-4}$; in figure~\ref{fig:ql} this arises from shifts of the lepton-doublet charges by two units, not from RHN charges. Second, benchmarks with the same $p_{\rm eff}$ give scales that agree to within a factor of about two, even when they belong to different branches. Cosmology alone therefore measures $p_{\rm eff}$, not the branch.

The benchmark classification is given in table~\ref{tab:branches} in the main text.

For each factorisable texture, we also check the cancellation numerically. We compare the active-neutrino matrix obtained by solving equation \ref{eq:activenu} with the factorised expression \ref{eq:cancel}. We define the relative residual 
\begin{equation}
    \delta_{\rm fac}=\frac{\|m_{\nu}^{\rm solve}-m_{\nu}^{\rm fac}\|}{\|m_{\nu}^{\rm solve}\|}
\end{equation} and enforce $\delta_{\rm fac}<10^{-10}$ to filter models.

\subsection{Non-factorisable RHN-sensitive regime}
A common factorisation can fail when the signed sums cross zero differently across the entries. An indicator for one nominal contraction is
\begin{equation}
p_{ijkl}=|q_{N_k}-q_{L_i}|+|q_{N_l}-q_{L_j}|-|q_{N_k}+q_{N_l}|+1.\label{eq:pijkl}
\end{equation}
If all signed arguments lie in a common linear branch, the $q_N$ terms cancel algebraically. If one argument changes branch, the triangle identity is lost and $p_{ijkl}$ retains RHN-charge dependence. However, $p_{ijkl}$ is not the complete exponent of $(m_\nu)_{ij}$ because the matrix inverse mixes cofactors. We use it to select candidate non-factorisable textures and then evaluate their full mass matrices.

The benchmarks D, E, and F of section~\ref{sec:results} share $q_L=(3,2,2)$ and $q_e=(-2,0,2)$, which produce the charged-lepton hierarchy $(1,\eps^2,\eps^5)$, and have non-universal RHN charges in the opposite-sign branch. Their Dirac and Majorana exponent matrices factorise separately, but with RHN vectors of opposite sign, so they are non-factorisable in the sense of eq.~\eqref{eq:Majorana_factor_condition}. Their leading scaling is nevertheless given by eq.~\eqref{eq:branch_opp}. Normal ordering is denoted by NO, with $m_1<m_2<m_3$ and $\Delta m_{31}^2>0$.

\subsection{EFT range of the benchmarks}
Benchmarks with $p_{\rm eff}=-3$ in table~\ref{tab:branches} have $\vphi\simeq(1.7$-$3.7)\times10^{17}\,$GeV, that is $\vphi\simeq(0.07$-$0.15)\mpl$, and messenger scales larger by $1/(\sqrt2\eps)\simeq3.21$. For these points $G\mu$ is of order $0.1$ (tables~\ref{tab:nonfac_charge} and \ref{tab:charges-fac}) and thermal restoration is excluded by the bound below eq.~\eqref{eq:Tc}. They are retained only to display the charge scaling and are excluded from all physical statements.

\clearpage
\section{Flavour likelihood and coefficient marginalization}\label{sec:stats}
\subsection{Observables and scale matching}
For the initial selection we use $m_e/m_\mu=4.746\times10^{-3}$, $m_\mu/m_\tau=5.887\times10^{-2}$, $\Delta m_{21}^2/\Delta m_{31}^2=2.98\times10^{-2}$, $\sin^2\theta_{12}=0.308$, $\sin^2\theta_{23}=0.470$, and $\sin^2\theta_{13}=2.215\times10^{-2}$. The neutrino-oscillation inputs are taken from NuFIT 6.0~\cite{Esteban:2024eli}. We restrict the present analysis to the lepton sector and to these six observables; a comprehensive analysis should fit the six quark masses, three charged-lepton masses, four CKM parameters, two neutrino mass squared differences, three PMNS angles, and the Dirac phase. Inputs must be evolved to a common scale using renormalization-group equations (RGEs)~\cite{Antusch:2013rxa,Antusch:2005gp}. The running-input study of ref.~\cite{Antusch:2013rxa} assumes the MSSM above TeV energies and is cited here for the running-input methodology, rather than as a calculation for the present nonsupersymmetric model.

The size of threshold effects can be estimated at leading logarithmic order. Above a RHN threshold, the dimension-five neutrino operator obeys schematically $16\pi^2\dd\kappa/\dd\ln\mu\supset(Y_eY_e^\dagger)\kappa+\kappa(Y_eY_e^\dagger)^T+(Y_\nu Y_\nu^\dagger)\kappa+\kappa(Y_\nu Y_\nu^\dagger)^T$. A neutrino Yukawa eigenvalue $y_\nu$ produces a fractional correction $\delta\kappa/\kappa\sim y_\nu^2\ln(\Lambda/M_N)/(16\pi^2)$. For $y_\nu=1$ and a four-decade interval, the correction is about $0.058$, comparable to current precision in some oscillation quantities. RHNs should therefore be integrated out sequentially at their Takagi masses~\cite{Antusch:2005gp,Bergstrom:2010id}.

\subsection{Natural coefficient priors}
We write $c^f_{ij}=r^f_{ij}e^{i\varphi^f_{ij}}$, with baseline priors $\ln r^f_{ij}\sim U(\ln 1/2,\ln2)$ and $\varphi^f_{ij}\sim U(0,2\pi)$. A log-uniform magnitude prior treats multiplicative deviations above and below unity symmetrically. We also consider the wider intervals $[1/3,3]$ and $[1/5,5]$ to check the dependence on the coefficient prior. Magnitudes extending up to $4\pi$ would constitute an extreme perturbativity stress test rather than a definition of order one, and are not used.

If there are $N_c$ independent coefficients and every magnitude is allowed to range over a factor $R$, the prior hypervolume grows as $(2\ln R)^{N_c}$. When there are dozens of coefficients, a broad prior gives considerable freedom to compensate for the charge hierarchy. This explains why almost every charge assignment can be fitted when the coefficient range extends to $4\pi$. The physically relevant output is therefore a prior-weighted fit fraction or Bayesian evidence, not merely the minimum $\chi^2$.

\subsection{Likelihood, posterior, and analytical scale extraction}
For approximately Gaussian measurements,
\begin{equation}
\mathcal L_{\rm flav}\propto e^{-\chi^2_{\rm flav}/2},\quad
 \chi^2_{\rm flav}=\sum_a\frac{\mathrm{ln}^2 [O_a^{\rm th}(\textbf{c},\textbf{q},v_{\phi})/O_a^{\rm exp}]}
 {(\sigma_{a,\rm exp}/O_a^{\rm exp})^2+\sigma_{a,\rm th}^2}.\label{eq:chi2}
\end{equation}
The index $a$ labels observables, $\bm c$ denotes coefficients, $\bm q$ denotes charges, and we take $\sigma_{\rm th}=\rm ln 3$. We used the diagonal Gaussian approximation in our analysis with fits to the experimental values in table \ref{tab:likelihood}. \IfFileExists{observables.tex}{\input{observables}}{\par\noindent\refstepcounter{table}\label{tab:likelihood}\emph{Table~\thetable. External table placeholder. Add \texttt{\detokenize{observables.tex}} to restore the supplied table.}\par} The convergence checks and stability across random seeds are reported in table \ref{tab:convergence}. \IfFileExists{convergence.tex}{\input{convergence}}{\par\noindent\refstepcounter{table}\label{tab:convergence}\emph{Table~\thetable. External table placeholder. Add \texttt{\detokenize{convergence.tex}} to restore the supplied table.}\par}

Because $m_\nu\propto\vphi^{-1}$ while mixing angles and neutrino mass ratios are independent of the overall $\vphi$, we can fix the scale analytically for each coefficient draw. We first compute the Takagi masses $\widetilde m_i$ at a reference $\vphi^{\rm ref}$. For normal ordering, provided that $\Delta\widetilde m_{31}^2$ is nonzero, we obtain
\begin{equation}
\vphi=\vphi^{\rm ref}\sqrt{\Delta\widetilde m_{31}^2\over\Delta m_{31,\rm obs}^2}.\label{eq:rescale}
\end{equation}
 This rescaling follows from $m_i\propto1/\vphi$, so each mass squared difference scales as $\vphi^{-2}$. Equation~\eqref{eq:rescale} eliminates one numerical sampling dimension and guarantees exact normalization to the atmospheric splitting. The solar ratio, angles, and phases then determine the flavour likelihood. Within our fixed-scale treatment, which neglects RGE running of the neutrino masses, eq.~\eqref{eq:rescale} is exact and does not require iteration.

For a charge class $\mathcal C$, the posterior is
\begin{equation}
p(\vphi|D,\mathcal C)\propto\int\dd\bm c\,\mathcal L_{\rm flav}(D|\vphi,\bm c,\mathcal C)\pi(\bm c)\delta(\vphi-\vphi(c)).\label{eq:post}
\end{equation}
Here $D$ denotes the data, $\pi$ denotes a prior density, and the integral marginalizes nuisance coefficients. Where $p(\vphi|D,\mathcal C)$ is the likelihood-weighted distribution of the rescaled values and $\vphi$ is fixed for every coefficient draw. For each class the posterior is summarized by its median and central 68\% and 95\% credible intervals (figure~\ref{fig:priorscan}), and the accepted fraction of prior draws is given in table~\ref{tab:convergence}. Our results come from the likelihood-weighted distribution induced by coefficient sampling. An exclusion based on a starred benchmark is justified only when the posterior width is negligible.

\clearpage
\section{Global strings, Goldstone radiation, and gravitational waves}\label{sec:gw}
Throughout this section we assume the post-inflationary thermal history specified around eq.~\eqref{eq:Tc}: $T_{\rm max}>T_c$, subsequent radiation domination, and explicit $U(1)_{\rm FN}$ breaking small enough that $m_a\ll H$ throughout the emission epochs contributing to the displayed spectra.  The calculated SGWB and $\Delta N_{\rm eff}$ therefore apply to a long-lived global-string network.
\subsection{Classical string profile and tension}
For a straight unit-winding string along the $z$ axis, write $\phi(r,\vartheta)=\vphi f(r)e^{i\vartheta}/\sqrt2$, where $(r,\vartheta)$ are polar coordinates transverse to the string and $f(0)=0$, $f(\infty)=1$. This is the usual global-string ansatz, whose tension has a logarithmic divergence~\cite{Vilenkin:1981kz,Chang:2019mza,Chang:2021afa}. The energy per unit length is
\begin{equation}
\mu=2\pi\int r\dd r\left[{\vphi^2\over2}\left(f'^2+{f^2\over r^2}\right)+{\lambda_\phi\vphi^4\over4}(f^2-1)^2\right].\label{eq:tensionint}
\end{equation}
At $r\gg\delta$, $f\to1$ and the angular-gradient term gives $\dd\mu/\dd r\simeq\pi\vphi^2/r$. Integrating from the core width $\delta\sim m_\sigma^{-1}$ to an infrared distance $L$ yields
\begin{equation}
\mu(t)\simeq\pi\vphi^2\ln{L(t)\over\delta}+\mu_{\rm core}.\label{eq:tension}
\end{equation}
The global-string tension depends on the infrared scale through this logarithm. Taking $L\sim t$, $\delta^{-1}\sim\sqrt{2\lambda_\phi}\vphi$, and defining $\mathcal N(t)=\ln[t\sqrt{2\lambda_\phi}\vphi]$, one has $G\mu\simeq\pi G\vphi^2\mathcal N$. Using the reduced Planck mass, $\mathcal{M}_{\rm Pl}$, $G=1/(8\pi\mathcal{M}_{\mathrm{Pl}}^2)$, hence $G\mu\simeq\mathcal N\vphi^2/(8\mathcal{M}_{\mathrm{Pl}}^2)$. For $\mathcal N=70$ and $\vphi=10^{15}\,$GeV, this gives $G\mu\simeq1.5\times10^{-6}$; for $10^{12}\,$GeV, it gives $1.5\times10^{-12}$. Since $\mathcal N$ grows logarithmically with time, from values of order $70$ at the emission epochs relevant for interferometers to values above $100$ at late times, any tabulated $G\mu$ depends on the time at which $\mathcal N$ is evaluated; the value of $\mathcal N$ used for each quoted $G\mu$ is stated with the corresponding table.

Analytical one-scale modeling calibrated to simulations and direct field theory simulations both indicate that global-string network parameters carry significant logarithmic and extrapolation uncertainties~\cite{Chang:2021afa,Gorghetto:2018myk,Gorghetto:2020qws}. The network contains long strings with characteristic separation $L_s\sim t/\sqrt\xi$, where $\xi$ is the dimensionless string length per Hubble volume. The long-string density is $\rho_\infty\sim\xi\mu/t^2$. Global-string simulations find logarithmic evolution of network properties rather than perfect scaling~\cite{Gorghetto:2018myk,Gorghetto:2020qws}. Extrapolating from the logarithms accessible in simulations to the cosmological value introduces an uncertainty in the prediction.

\subsection{Loop formation and lifetime}
We take a loop formed at time $t_i$ to have initial length $\ell_i=\alpha t_i$, where $\alpha$ is the initial size in horizon units. Its energy is $E=\mu\ell$. Gravitational radiation carries power $P_{\rm GW}=\Gamma_{\rm GW}G\mu^2$, while Goldstone radiation carries $P_a=\Gamma_a\vphi^2$~\cite{Chang:2019mza,Chang:2021afa}. Direct loop simulations find scalar emission to dominate over gravitational emission for sub-Planckian symmetry-breaking scales~\cite{BaezaBallesteros:2023say}. The dimensionless parameters $\Gamma_{\rm GW}$ and $\Gamma_a$ describe the trajectory dependence and the efficiency of the two emission channels. Energy conservation gives
\begin{equation}
{\dd(\mu\ell)\over\dd t}=-\Gamma_{\rm GW}G\mu^2-\Gamma_a\vphi^2.\label{eq:loss}
\end{equation}
If the logarithmic time dependence of $\mu$ is neglected over one loop lifetime, then
\begin{equation}
\ell(t)=\alpha t_i-\left(\Gamma_{\rm GW}G\mu+{\Gamma_a\vphi^2\over\mu}\right)(t-t_i).\label{eq:ellevol}
\end{equation}
Using $\mu\simeq\pi\vphi^2\mathcal N$, the Goldstone shrinkage rate is $\Gamma_a/(\pi\mathcal N)$, whereas the gravitational rate is $\Gamma_{\rm GW}G\pi\vphi^2\mathcal N$. Their ratio is
\begin{equation}
{P_{\rm GW}\over P_a}={\Gamma_{\rm GW}\over\Gamma_a}G\pi^2\vphi^2\mathcal N^2.\label{eq:ratio}
\end{equation}
In the regime where \begin{align*}
    \frac{\pi}{8}\frac{\Gamma_{\mathrm{GW}}}{\Gamma_a}\mathcal{N}^2\frac{\vphi}{\mathcal{M}_{\rm Pl}^2} \ll 1
\end{align*} energy loss is dominated by Goldstone emission. The loop lifetime is consequently shortened relative to a local-string loop of the same tension, and suppresses the accumulated GW background relative to a local-string network of the same tension.

\subsection{Spectral density}
The observable is $\Omega_{\rm GW}(f)=\rho_c^{-1}\dd\rho_{\rm GW}/\dd\ln f$, where $f$ is the observed frequency and $\rho_c=3H_0^2/(8\pi G)$ is the present critical density. A loop of length $\ell$ emits at source-frame harmonics $f_{\rm em}=2k/\ell$, where $k=1,2,\ldots$. Redshift gives $f=(a/a_0)f_{\rm em}$.

For the spectrum and detector comparison we use the harmonic-sum conventions of~\cite{Auclair:2019wcv,Chang:2021afa}. Let $n(\ell,t)$ be the physical number density of loops per unit length, and let $P_k$ be the GW power in harmonic $k$, normalized by $\sum_kP_k=P_{\rm GW}$. The spectrum observed today is then
\begin{equation}
\Omega_{\rm GW}(f)={1\over\rho_c}\sum_{k=1}^{k_{\max}}{2k\over f}\int_{t_{\rm form}}^{t_0}\dd t\left({a(t)\over a_0}\right)^5 P_k(t)n\!\left({2k\over f}{a(t)\over a_0},t\right).\label{eq:Omega}
\end{equation}
The factor $(a/a_0)^4$ redshifts the emitted radiation density and one additional factor arises from changing the loop-length delta function to observed frequency. For cusp-dominated emission one often takes $P_k\propto k^{-4/3}$, while kink-dominated emission gives $k^{-5/3}$; the normalization is fixed by the finite harmonic sum~\cite{Auclair:2019wcv}. Global-string loops can have a model-dependent spectrum, so both the exponent and $k_{\max}$ should be varied.

During radiation domination, $a\propto t^{1/2}$ and a scaling loop distribution can produce an approximately broad plateau, modified by the time-dependent global-string logarithm and changes in the relativistic degrees of freedom. During matter domination, $a\propto t^{2/3}$ and the low frequency slope changes. The present frequency associated with loops born near a temperature $T$ scales approximately as $f_0\sim2[\alpha t(T)]^{-1}[a(T)/a_0]$. With $t\simeq0.301g_*^{-1/2}M_{\rm Pl}/T^2$, with unreduced Planck mass, and entropy conservation $aTg_{*s}^{1/3}=\mathrm{constant}$, one finds $f_0\propto T\,g_*^{1/2}g_{*s}^{-1/3}/\alpha$. Higher observed frequencies therefore correspond to earlier formation and emission.

\subsection{Goldstone dark radiation}
The treatment of Goldstone radiation as dark radiation in a global-string network follows refs.~\cite{Chang:2019mza,Chang:2021afa,Fu:2023nrn}. The Goldstone energy density obeys
\begin{equation}
\dot\rho_a+4H\rho_a=\mathcal P_a(t),\qquad \rho_a(t)=a^{-4}(t)\int^{t}\dd t'\,a^4(t')\mathcal P_a(t'),\label{eq:rhoa}
\end{equation}
where $\mathcal P_a$ is the power injected per physical volume from long strings and loops. The equivalent extra-neutrino density after electron-positron annihilation is
\begin{equation}
\Delta N_{\rm eff}={\rho_a+\rho_{\rm GW}\over \rho_\gamma}\,{8\over7}\left({11\over4}\right)^{4/3}.\label{eq:Neff}
\end{equation}
Here $\rho_\gamma$ is the photon energy density. Equation~\eqref{eq:Neff} assumes the emitted Goldstones remain decoupled and relativistic. If explicit breaking gives $a$ a mass large enough that the population becomes nonrelativistic, the cosmological treatment changes completely.

A scaling estimate follows from $\rho_\infty\sim\xi\mu/t^2$ and an order-one fraction of this energy being radiated per Hubble time, giving $\mathcal P_a\sim c_a\xi\mu/t^3$. In radiation domination, $a^4\propto t^2$, so eq.~\eqref{eq:rhoa} gives $\rho_a\sim c_a\xi\mu\ln(t/t_{\rm form})/t^2$. Since the total radiation density is $\rho_{\rm rad}=3/(32\pi Gt^2)$, the fractional dark radiation scales as $\rho_a/\rho_{\rm rad}\sim(32\pi/3)c_a\xi G\mu\ln(t/t_{\rm form})$. The estimate shows how the tension and the duration of emission enter the dark-radiation abundance. The current constraint on $\Delta N_{\rm eff}$ is set by Planck~\cite{Rev:Planck2018}, and the Simons Observatory is expected to improve the sensitivity substantially~\cite{Rev:SO2019}. Because $\rho_a/\rho_{\rm rad}$ and the gravitational-wave amplitude grow with $\vphi$, the dark-radiation bound and the interferometer reach probe overlapping ranges of $\vphi$, so the two must be compared within a common network model, as done for global and axion strings in refs.~\cite{Chang:2021afa,Rev:Gorghetto2021}. In figure~\ref{fig:rhn} the window between the projected interferometer reach and the current $\Delta N_{\rm eff}$ exclusion spans roughly $10^{13}$-$10^{16}\,$GeV.

\subsection{Detector signal-to-noise ratio}
For a detector or correlated detector pair $D$, define an effective energy-density noise $\Omega_{{\rm eff},D}(f)$. The optimal broadband signal-to-noise ratio is
\begin{equation}
\mathrm{SNR}_D^2=\mathcal T_D\int_{f_{\min}}^{f_{\max}}\dd f\left[{\Omega_{\rm GW}(f)\over\Omega_{{\rm eff},D}(f)}\right]^2,\label{eq:SNR}
\end{equation}
where $\mathcal T_D$ is the observing time. For cross-correlation searches, conventional factors of two and overlap-reduction functions are absorbed into $\Omega_{\rm eff}$. A plotted sensitivity curve is not itself a statistical exclusion. A quantitative reach calculation requires specifying $\mathcal T_D$, the detector configuration, foreground assumptions, and the threshold $\mathrm{SNR}_{\rm th}$.

\clearpage
\section{Charge dependent predictions}\label{sec:results}

\subsection{Heavy neutrino masses and the flavour breaking scale}

Figure~\ref{fig:rhn} displays the relation between the heaviest physical RHN mass, denoted by $M_{\rm RHN}$, and the FN breaking scale $\vphi$. The left vertical axis gives $\vphi$, the horizontal axis gives $M_{\rm RHN}$, the secondary right axis gives corresponding string tension $G\mu$, and the contours show the effective ratio$y_N=M_{\mathrm{RHN}}/v_{\phi}$. This ratio is not a single Lagrangian entry in a general texture. Rather, it is an eigenvalue-level measure of the effective Majorana coupling after FN suppressions and matrix diagonalization have been included. The diagonal boundary marked by $y_N>4\pi$ identifies the region in which this effective coupling is nonperturbative. The EFT condition $M_{N_3}<\Lambda=\vphi/(\sqrt2\eps)$ already implies $y_N<1/(\sqrt2\eps)\simeq3.2$, so retained points never approach this boundary; the line labelled $M_{N_3}=\Lambda$ is the operative constraint. The coloured horizontal bands indicate cosmological exclusion or projected sensitivity to $\vphi$ inferred from global string signals, while the flavour-compatible scan points show the spread induced by the FN charges and order-one coefficients.

We see from figure~\ref{fig:rhn} that a given RHN mass can correspond to different string signals. At a fixed $M_{\rm RHN}$, different FN suppressions can correspond to widely different values of $\vphi$, and hence to widely different values of $G\mu$. Conversely, a fixed $\vphi$ can support a broad range of RHN masses because the eigenvalues of $C_N\circ\eps^{|n^N|-1}$ depend on both the charge texture and the complex coefficients. The broad overlap of flavour-compatible points with several sensitivity bands demonstrates that a fit based only on unrestricted coefficients does not isolate individual charge assignments. For this reason we use the class posterior in eq.~\eqref{eq:post}: the relevant prediction is the probability distribution of $\vphi$ for a fixed texture class, not a single best fit point.

\paragraph{Extended description of figure~\ref{fig:rhn}.}
Correlation between the heaviest RHN mass $M_{\rm RHN}$ and the FN breaking scale $\vphi$. The secondary vertical axis shows string tension $G\mu$, with diagonal contours of $y_N=M_{\rm N_3}/\vphi$. Flavour-compatible FN realizations populate a broad region because both charge suppression and order-one coefficients affect the RHN eigenvalues. The dark contour represents the $68\%$ class posterior and the light contour represents the $95\%$ class posterior. The EFT line $M_{N_3}=\Lambda$, is the binding constraint.  Horizontal regions show current cosmological exclusion and the approximate ranges of $\vphi$ accessible to the indicated GW searches. The string tension is shown on the right y-axis with G$\mu$. The figure therefore compares three logically distinct requirements: compatibility with flavour data, perturbative consistency, and sensitivity to a global string background. Model I-A illustrates a point that violates the EFT bound.

\subsection{RHN-sensitive (opposite-sign branch) textures}

Figure~\ref{fig:qn} isolates the opposite-sign branch of section~\ref{sec:branches} using models A, B, C, D, E, and F which share $q_L=(3,2,2)$ and $q_e=(-2,0,2)$. Models A, B, and C have the universal RHN charges $q_N=(0,0,0)$, $(1,1,1)$, and $(2,2,2)$, respectively, and are formally factorisable with $b_i=q_{L_i}-2q_N$; models D, E, and F have non-universal RHN charges and are non-factorisable. In all six cases the RHN charges enter the inferred scale through eq.~\eqref{eq:branch_opp}. Model A has $n^N_{ij}=0$ throughout, so its scale carries the bare-mass ambiguity discussed in section~\ref{sec:model}. The horizontal axis is the heaviest active neutrino mass $m_3$, and the vertical axis is $\vphi$. For fixed charges and coefficients, eq.~\eqref{eq:seesaw} implies $m_3\propto\vphi^{-1}$, so the benchmark predictions appear as straight lines with positive slope when $\vphi$ is plotted against $m_3^{-1}$, or equivalently with slope $-1$ in the $(\log m_3,\log\vphi)$ convention used in the figure. The vertical reference selects the value of $m_3$ associated with the observed atmospheric mass splitting in normal ordering. Stars identify representative median coefficient realizations, while the surrounding bands show the variation induced by the coefficient ensemble.

The intersections with the measured neutrino scale show the charge dependence in figure~\ref{fig:qn}. Increasing the common RHN charge by one shifts the inferred scale by approximately $\eps^{-4}=426.9$ for this branch. The numerical sequence $2.03\times10^{12}$, $8.68\times10^{14}$, and $3.70\times10^{17}\,$GeV follows this scaling to high accuracy, with consecutive ratios $426.6$ and $426.2$, close to the prediction of eq.~\eqref{eq:branch_opp}. Consequently, charge assignments that are almost indistinguishable at the level of mass hierarchies can predict a string background below planned sensitivity, within the reach of multiple experiments, or in conflict with dark radiation constraints. In this branch the RHN charges therefore enter the cosmological prediction through the absolute-value exponents. The information transmitted is $q_N^{\max}$, not the full RHN charge vector: model D shares $p_{\rm eff}=1$ with model B, and models E and F share $p_{\rm eff}=-3$ with model C, and their scales agree to within a factor of about $2$ (table~\ref{tab:branches}).

The width of the coefficient bands must also be taken into account. A median point entering an excluded region does not imply that the full charge class is excluded if a substantial part of the band remains allowed. To constrain a charge class, we integrate over the flavour-weighted coefficient distribution and apply the cosmological likelihood. The distinction between a representative point and a class level probability is retained explicitly in eq.~\eqref{eq:PD}.

\paragraph{Extended description of figure~\ref{fig:qn}.}
Inference of $\vphi$ from the heaviest active neutrino mass $m_3$ for the RHN-sensitive models A, B, and C with democratic RHN charge assignments; and models D, E, and F with undemocratic RHN charge assignments, all in the opposite-sign branch. The models have identical lepton doublet and charged lepton singlet charges; models A, B, and C differ by a unit shift of the common RHN charge. The diagonal curves show the leading dependence $m_3\propto\vphi^{-1}$. The vertical reference indicates the value selected by the measured atmospheric mass splitting, the stars denote representative median coefficient realizations, and the surrounding regions show the order one coefficient spread. Horizontal regions indicate cosmological exclusion and approximate GW sensitivity. The displacement by nearly $\eps^{-4}$ between consecutive models demonstrates that RHN charges can change the predicted global string signal by several orders of magnitude without changing the leading charged lepton hierarchy. The vertical line shows the DESI DR2+CMB bound, $\sum m_\nu<0.064\,$eV at $95\%$ confidence under $\Lambda$CDM~\cite{Rev:DESI2025}, mapped to the plotted neutrino mass in normal ordering. Points above $\sim10^{16}\,$GeV lie outside the thermal restoration constraint (section~\ref{sec:model}). The annotation ``$q_N\geq3$: $q_N$ cancels'' marks the onset of the same-sign branch for $q_L=(3,2,2)$, where eq.~\eqref{eq:branch_same} applies and the scale no longer grows with $q_N$.

The charges and flavour fits for the representative non-factorisable models are given in tables \ref{tab:nonfac_charge} and \ref{tab:flavour-nonfac}. For model D, the Yukawa textures are
\begin{equation}
    Y^e \sim \begin{pmatrix}\epsilon^{5} & \epsilon^{3} & \epsilon\\\epsilon^{4} & \epsilon^{2} & 1\\\epsilon^{4} & \epsilon^{2} & 1\end{pmatrix}, \; Y^D\sim\begin{pmatrix}\epsilon^{3} & \epsilon^{2} & \epsilon^{2}\\\epsilon^{2} & \epsilon & \epsilon\\\epsilon^{2} & \epsilon & \epsilon\end{pmatrix},\; Y^N\sim \begin{pmatrix}1 & \epsilon & \epsilon\\\epsilon & \epsilon^{2} & \epsilon^{2}\\\epsilon & \epsilon^{2} & \epsilon^{2}\end{pmatrix}
\end{equation}
Model D lies above the nominal BBO reach with $P_{\rm BBO}\simeq0.95$ (table~\ref{tab:convergence}) but below the reach of LISA, ET, and CE in figure~\ref{fig:rhn}; its detectability therefore depends on the detector and must be stated probabilistically rather than as a binary statement. For model E we obtain \begin{equation}
   Y^D\sim \begin{pmatrix}\epsilon^{3} & \epsilon & \epsilon\\\epsilon^{2} & 1 & 1\\\epsilon^{2} & 1 & 1\end{pmatrix},\; Y^N \sim \begin{pmatrix}1 & \epsilon^{2} & \epsilon^{2}\\\epsilon^{2} & \epsilon^{4} & \epsilon^{4}\\\epsilon^{2} & \epsilon^{4} & \epsilon^{4}\end{pmatrix}
\end{equation} Within the adopted network and dark-radiation model, this texture lies above the $\Delta N_{\rm eff}$ threshold and is therefore disfavoured. For model F the corresponding textures are \begin{equation}
    Y^D\sim \begin{pmatrix}\epsilon^{2} & \epsilon & \epsilon\\\epsilon & 1 & 1\\\epsilon & 1 & 1\end{pmatrix},\; Y^N \sim \begin{pmatrix}\epsilon^{2} & \epsilon^{3} & \epsilon^{3}\\\epsilon^{3} & \epsilon^{4} & \epsilon^{4}\\\epsilon^{3} & \epsilon^{4} & \epsilon^{4}\end{pmatrix}
\end{equation}
Within the same assumptions, this texture is disfavoured for the same reason as model E; models E and F also lie outside the thermal restoration limit. Models D, E, and F share the same $Y^e$ texture and yield indistinguishable distributions of the flavour observables (table~\ref{tab:flavour-nonfac}), so flavour data alone do not discriminate between them.
\IfFileExists{nonfactorcharge.tex}{\input{nonfactorcharge}}{\par\noindent\refstepcounter{table}\label{tab:nonfac_charge}\emph{Table~\thetable. External table placeholder. Add \texttt{\detokenize{nonfactorcharge.tex}} to restore the supplied table.}\par}
\IfFileExists{nonfacobservables.tex}{\input{nonfacobservables}}{\par\noindent\refstepcounter{table}\label{tab:flavour-nonfac}\emph{Table~\thetable. External table placeholder. Add \texttt{\detokenize{nonfacobservables.tex}} to restore the supplied table.}\par}

\subsection{Factorisable RHN-cancelling (same-sign branch) textures}

Figure~\ref{fig:ql} presents the complementary same-sign regime. Here the RHN suppression matrices cancel exactly as shown in eq.~\eqref{eq:cancel}, and eq.~\eqref{eq:branch_same} shows that the inferred scale depends only on the lepton-doublet charges. The three curves correspond to $q_L=(-3,-2,-2)$, $(-1,0,0)$, and $(1,2,2)$, so neighbouring models differ by two units of every lepton-doublet charge. Consecutive values of $\vphi$ therefore differ by approximately $\eps^{-4}=426.9$: the medians $2.02\times10^{12}$, $8.64\times10^{14}$, and $3.69\times10^{17}\,$GeV have ratios $427.7$ and $427.1$, in agreement with eq.~\eqref{eq:branch_same}. The numerical sequence thus follows the spacing expected from the factorised seesaw. The RHN charges of models B and C differ, but this difference does not affect $\vphi$, as expected in this branch.

It is useful to compare this result with figure~\ref{fig:qn}. Figure~\ref{fig:qn} uses cosmology to retain information about RHN charges that survive in the opposite-sign branch. Figure~\ref{fig:ql} instead shows that, after exact RHN cancellation, the global string signal probes the lepton doublet suppression directly. The highest curves require scales close to or above the reduced Planck mass and therefore lie outside the thermal restoration limit. The lower curves remain parametrically self consistent and span regions ranging from low sensitivity to strong cosmological reach. The two branches carry different flavour information, but a single measured scale does not reveal which branch is realized: the same-sign and opposite-sign sequences in figures~\ref{fig:ql} and \ref{fig:qn} occupy the same three decades of $\vphi$, and members with equal $p_{\rm eff}$ differ only by the order-one factor $C_{\rm eff}$ in table~\ref{tab:branches}.

As in figure~\ref{fig:qn}, the stars represent central coefficient realizations rather than complete confidence regions. In particular, a star inside the dark radiation region can coexist with an allowed tail of the coefficient distribution. We therefore use the integrated exclusion and detection probabilities when interpreting a charge class.

\par 
We give the illustrative models and their flavour predictions as the median and $68\%$ credible interval of each flavour observable over the coefficient ensemble, in Tables \ref{tab:charges-fac} and \ref{tab:flavour-fac}. Because the three models differ by a common shift of $q_L$ and $q_e$, their charged-lepton matrices are identical and their light-neutrino matrices differ only by an overall power of $\eps$; the dimensionless flavour observables in table~\ref{tab:flavour-fac} are therefore identical, and only $\vphi$ distinguishes the models.

\IfFileExists{factorisablecharges.tex}{\input{factorisablecharges}}{\par\noindent\refstepcounter{table}\label{tab:charges-fac}\emph{Table~\thetable. External table placeholder. Add \texttt{\detokenize{factorisablecharges.tex}} to restore the supplied table.}\par}
\IfFileExists{FactorisableObservables.tex}{\input{FactorisableObservables}}{\par\noindent\refstepcounter{table}\label{tab:flavour-fac}\emph{Table~\thetable. External table placeholder. Add \texttt{\detokenize{FactorisableObservables.tex}} to restore the supplied table.}\par}
For model A, we obtain the Yukawa textures 
\begin{equation}
    Y^D \sim\begin{pmatrix}\epsilon^{4} & \epsilon^{4} & \epsilon^{4}\\\epsilon^{3} & \epsilon^{3} & \epsilon^{3}\\\epsilon^{3} & \epsilon^{3} & \epsilon^{3}\end{pmatrix},\;Y^N \sim \begin{pmatrix}\epsilon^{2} & \epsilon^{2} & \epsilon^{2}\\\epsilon^{2} & \epsilon^{2} & \epsilon^{2}\\\epsilon^{2} & \epsilon^{2} & \epsilon^{2}\end{pmatrix},\; Y^e \sim \begin{pmatrix}\epsilon^{5} & \epsilon^{3} & \epsilon\\\epsilon^{4} & \epsilon^{2} & 1\\\epsilon^{4} & \epsilon^{2} & 1\end{pmatrix}
\end{equation}
In the present setup, the associated GW signal lies outside the adopted experimental reach. The neutrino textures for model B are 
\begin{equation}
    Y^D\sim \begin{pmatrix}\epsilon^{2} & \epsilon^{2} & \epsilon^{2}\\\epsilon & \epsilon & \epsilon\\\epsilon & \epsilon & \epsilon\end{pmatrix}, \; Y^N \sim \begin{pmatrix}\epsilon^{2} & \epsilon^{2} & \epsilon^{2}\\\epsilon^{2} & \epsilon^{2} & \epsilon^{2}\\\epsilon^{2} & \epsilon^{2} & \epsilon^{2}\end{pmatrix}
\end{equation}
Under the detector assumptions used in figure~\ref{fig:ql}, this texture lies in the detectable region. For model C they become 
\begin{equation}
    Y^D\sim \begin{pmatrix}\epsilon & \epsilon & \epsilon\\1 & 1 & 1\\1 & 1 & 1\end{pmatrix}, \; Y^N\sim \begin{pmatrix}\epsilon^{4} & \epsilon^{4} & \epsilon^{4}\\\epsilon^{4} & \epsilon^{4} & \epsilon^{4}\\\epsilon^{4} & \epsilon^{4} & \epsilon^{4}\end{pmatrix}
\end{equation}
Within the adopted cosmological model, this texture lies in the disfavoured region shown in figure~\ref{fig:ql}, and with $\vphi\simeq0.15\mpl$ it also lies above the thermal restoration limit. Models A, B, and C share the same $Y^e$ texture, chosen to reproduce the charged-lepton hierarchy, but differ in their $Y^D$ and $Y^N$ structures.

\paragraph{Extended description of figure~\ref{fig:ql}.}
Inference of $\vphi$ from $m_3$ in the factorisable RHN-cancelling regime. The diagonal curves correspond to lepton-doublet charges shifted by two units between neighbouring models, while the RHN suppressions cancel from the seesaw relation. The separation of neighbouring intersections is approximately $\eps^{-4}$, consistently with eq.~\eqref{eq:branch_same} for a two-unit shift. Stars mark representative median coefficient realizations, surrounding regions indicate the coefficient spread, and horizontal regions show cosmological exclusion and approximate GW reach. Curves extending to scales near or above $\mathcal{M}_{\rm Pl}$, the reduced Planck mass, that pass mass hierarchy cuts will violate thermal restoration and thus demonstrate a formal extrapolation rather than a physical exclusion within our adopted thermal history.

\subsection{Frequency-dependent stochastic backgrounds}

Assuming the post-inflationary, radiation-dominated thermal history and long-lived global-string network specified in sections~\ref{sec:model} and \ref{sec:gw}, figure~\ref{fig:spectrum} maps two representative symmetry-breaking scales into the frequency domain. The benchmark from the RHN-sensitive class uses model D with $\vphi=4.07\times 10^{14} ,$GeV, while the factorisable example uses model B with $\vphi=8.64\times10^{14}\,$GeV. The horizontal axis is the present frequency $f$, and the vertical axis is $h^2\Omega_{\rm GW}(f)$, where $h$ is the reduced Hubble constant defined by $H_0=100h\,\mathrm{km\,s^{-1}\,Mpc^{-1}}$. The experimental curves cover complementary frequency windows, from pulsar timing at nanohertz frequencies through space-based interferometry at millihertz frequencies to terrestrial interferometry at frequencies of order $1$ to $10^3\,$Hz.

The long duration of emission from the scaling network gives a broad spectrum in both cases. The two benchmarks belong to different branches but share $p_{\rm eff}=1$ (table~\ref{tab:branches}), so their scales differ only by the factor $8.64/4.07\simeq2.1$ that arises from order-one coefficients. Their amplitudes differ by roughly an order of magnitude, consistent with an amplitude scaling approximately as $\vphi^4$. The higher scale benchmark has a larger amplitude because $G\mu\propto\vphi^2\mathcal N$. At the level of instantaneous loop power, $P_{\rm GW}\propto G\mu^2$ suggests a strong dependence on $\vphi$; the final separation of the spectra is moderated by the Goldstone-dominated loop lifetime, the evolving loop population, and the logarithmic time dependence of the tension. The spectral shape also depends on the network evolution. A signal appearing consistently across separated frequency bands would test the predicted broad spectrum and help distinguish a global string origin from a narrow or transient source.

The scale bands in figures~\ref{fig:rhn}-\ref{fig:ql} provide only an approximate indication of detector reach. Detectability is not a horizontal threshold in $\vphi$ alone. It depends on the overlap of the full spectral shape with a detector response, the observing time, foreground assumptions, and the SNR criterion in eq.~\eqref{eq:SNR}. The two displayed spectra illustrate a complementary point to figures~\ref{fig:qn} and \ref{fig:ql}. Textures from different branches with the same effective seesaw power produce spectra of similar shape whose amplitudes differ by an amount comparable to the order-one coefficient spread, so a measured spectrum alone does not identify the branch. Signals in markedly different experimental regimes arise instead from textures that differ in $p_{\rm eff}$.

\paragraph{Extended description of figure~\ref{fig:spectrum}.}
Present day SGWB spectra for two representative FN textures. The non-factorisable, RHN-sensitive, model is D with $\vphi=4.07\times10^{14}\,$GeV, while the factorisable example is model B with $\vphi=8.64\times10^{14}\,$GeV. Sensitivity curves illustrate the frequency coverage of pulsar timing, space-based interferometers, atom interferometers, and terrestrial interferometers. Both models have $p_{\rm eff}=1$; the amplitude difference of roughly one order of magnitude follows from the factor of about two between their scales and the $\vphi$ dependence of the global string tension, while the detailed shape reflects the loop distribution, Goldstone-dominated decay, cosmic expansion, and changes in relativistic degrees of freedom.

\subsection{From benchmark curves to class probabilities}

For a charge class $\mathcal C$ and detector $D$, the predictive detection probability is
\begin{equation}
P_D(\mathcal C)=\int\dd\theta\,p(\theta|D_{\rm flav},\mathcal C)\,\Theta[\mathrm{SNR}_D(\theta)-\mathrm{SNR}_{\rm th}],\label{eq:PD}
\end{equation}
where $\theta$ contains coefficients, $\vphi$, scalar couplings, and string network nuisance parameters, while $\Theta$ is the Heaviside function. A corresponding exclusion probability replaces the SNR condition by a cosmological likelihood threshold. This formulation distinguishes three statements: a benchmark is detectable, most natural realizations are detectable, or the complete class is excluded. Only the latter two support model-level conclusions.

A useful discrimination statistic between classes $\mathcal C_1$ and $\mathcal C_2$ is the Bayes factor $B_{12}=p(D_{\rm flav},D_{\rm GW}|\mathcal C_1)/p(D_{\rm flav},D_{\rm GW}|\mathcal C_2)$. The evidence integrates over coefficient and string uncertainties and automatically penalizes textures that fit only in small tuned volumes. In the absence of a signal, $D_{\rm GW}$ is a frequency-dependent upper-limit likelihood rather than a hard horizontal cut in $\vphi$. Figures~\ref{fig:rhn}-\ref{fig:spectrum} illustrate the parameter dependence, while eq.~\eqref{eq:PD} defines the quantitative model comparison.

\clearpage
\section{Robustness and theoretical systematics}\label{sec:robust}
\subsection{Coefficient and matrix-inversion uncertainties}
\begin{figure}[tbp]
\centering
\figureasset{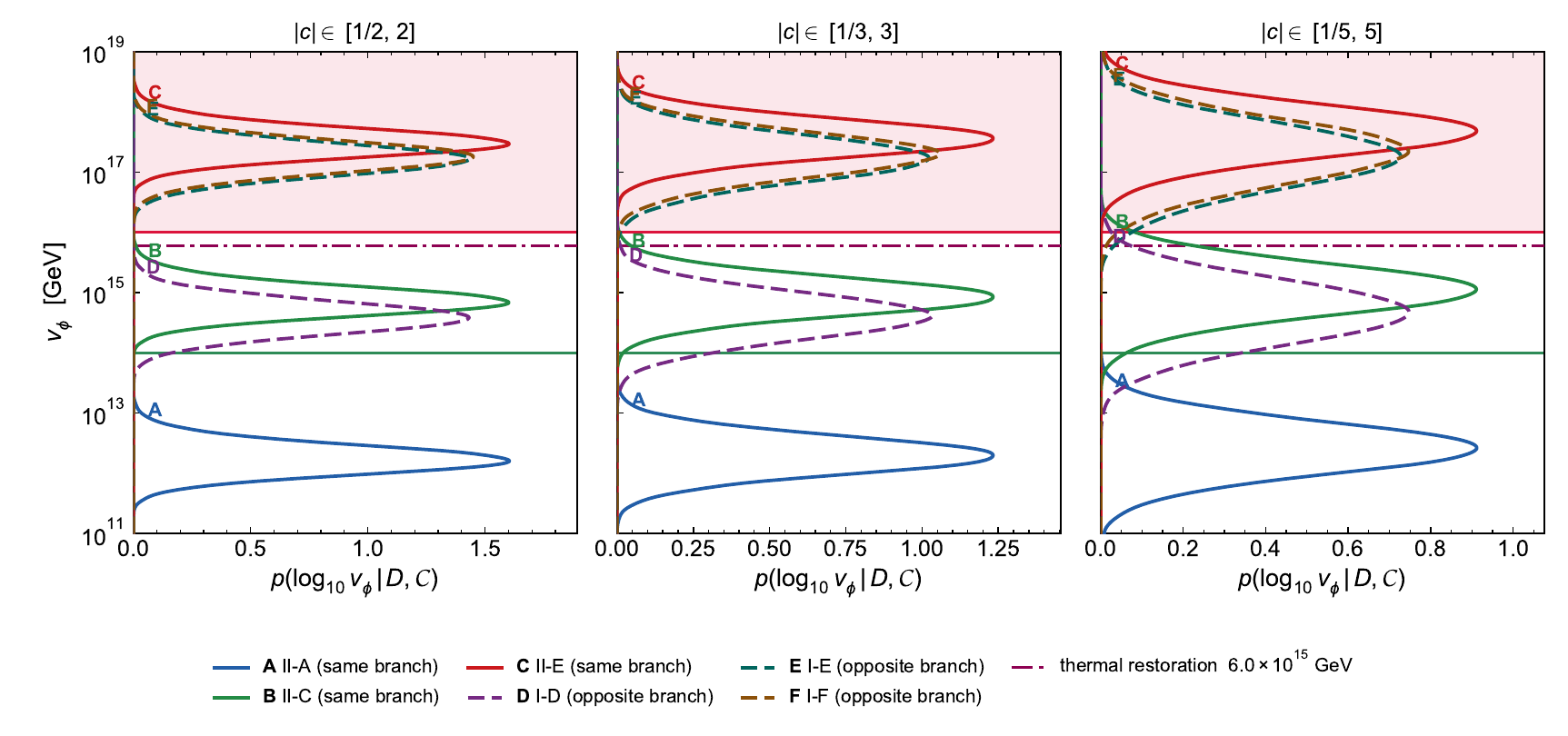}{65mm}
\caption{Marginalized posterior for $\mathrm{log_{10}}v_{\phi}$ for each displayed charge class and for coefficient magnitudes in $[1/2,2]$, $[1/3,3]$, and $[1/5,5]$ (left to right). The labels II-A, II-C, and II-E denote the same-sign classes of figure~\ref{fig:ql}, and I-D, I-E, and I-F the opposite-sign classes D, E, and F of figure~\ref{fig:qn}. The shaded region is excluded by $\Delta N_{\rm eff}$, and the dotted line shows the maximal $v_{\phi}$ where thermal restoration is possible, given our choice of thermal parameters.}
  \label{fig:priorscan}
\end{figure}

To check the numerical stability of the result, we compare the median and width of $\mathrm{log_{10}}v_{\phi}$ for the coefficient-magnitude ranges $[1/2,2]$, $[1/3,3]$, and $[1/5,5]$. In Fig. \ref{fig:priorscan}, the comparison shows that the distributions shift and broaden, while the qualitative charge ordering and equal-power overlap has been retained. Classes with different $p_{\rm eff}$ remain separated for all three priors, whereas classes with equal $p_{\rm eff}$, such as B and D, overlap, in line with table~\ref{tab:branches}.
The number of draws for each class, together with numerical validation and rejections from perturbativity cuts, is reported in Table ~\ref{tab:numerics}. \IfFileExists{numerics.tex}{\input{numerics}}{\par\noindent\refstepcounter{table}\label{tab:numerics}\emph{Table~\thetable. External table placeholder. Add \texttt{\detokenize{numerics.tex}} to restore the supplied table.}\par}

\subsection{String-network uncertainty}
Recent global-loop field theory results emphasize that particle emission may substantially reduce the GW yield, making this nuisance treatment essential~\cite{BaezaBallesteros:2023say}. The nuisance set should include $\alpha$, $\Gamma_{\rm GW}$, $\Gamma_a$, the loop-production normalization, the harmonic index, $k_{\max}$, the core contribution to $\mu$, and the extrapolation of $\xi(\mathcal N)$. The spectrum should be recomputed for every sampled nuisance point rather than rescaled only in amplitude, because the loop lifetime also changes. Local-string loop distributions such as ref.~\cite{BlancoPillado:2013qja} provide useful benchmarks but cannot be imported without accounting for the dominant Goldstone channel.

\subsection{Explicit global-symmetry breaking}
We next consider the effect of explicit breaking on the defect network.  For the renormalizable potential in eq.~\eqref{eq:V}, the vacuum manifold is $U(1)_{\rm FN}\simeq S^1$, so $\pi_1(S^1)=\mathbb Z$ and the phase transition produces global strings.  There are no disconnected vacua and hence no domain walls at this stage.  The transformation $\phi\to-\phi$ does not define a separately broken accidental $\mathbb Z_2$: it is simply one element of the continuous $U(1)_{\rm FN}$.

Quantum-gravity effects may explicitly break the global symmetry.  For
\begin{equation}
 \Delta V=\frac{\kappa_n\phi^n}{\mpl^{n-4}}+\mathrm{h.c.},
 \label{eq:explicit_breaking}
\end{equation}
writing $\phi=(\vphi/\sqrt2)e^{ia/\vphi}$ gives an angular potential proportional to $\cos(na/\vphi+\arg\kappa_n)$ and leaves a residual $Z_n$ symmetry.  Expanding about a minimum gives parametrically
\begin{equation}
 m_a^2\sim n^2|\kappa_n|\frac{\vphi^{n-2}}{2^{n/2-1}\mpl^{n-4}}.
 \label{eq:ma}
\end{equation}
When $H\sim m_a$, the angular field responds to this potential and domain walls bounded by strings form.  If the physical domain-wall number is one, the wall tension pulls the strings together and the network collapses; the SGWB integral in eq.~\eqref{eq:Omega} must then be terminated at the collapse time.  If the domain-wall number exceeds one and the vacua remain degenerate, the network is stable and generally cosmologically unacceptable unless a further bias lifts the degeneracy.  The resulting string-wall evolution follows the usual treatment of explicit breaking and discrete remnants~\cite{Preskill:1982cy}.

For the baseline spectra we assume that the explicit breaking is sufficiently suppressed that $m_a\ll H$ during all emission times contributing appreciably to the detector bands under consideration.  In this regime the Goldstone is effectively massless, the long-lived global-string calculation is self-consistent, and eq.~\eqref{eq:Neff} treats the emitted quanta as relativistic dark radiation.  If $m_a$ becomes comparable to $H$ earlier, both the SGWB and $\Delta N_{\rm eff}$ must be recomputed for the finite-lived string-wall network.
\subsection{RG, thermal history, and EFT bounds}
Running and thresholds should be propagated into both the fit and vacuum consistency. Large neutrino Yukawas contribute negatively to the Higgs quartic beta function, schematically $16\pi^2\beta_{\lambda_H}\supset-2\Tr[(Y_\nu^\dagger Y_\nu)^2]+4\lambda_{H\phi}^2$, so the portal can partially compensate the destabilizing seesaw contribution. A complete high-scale fit should verify that quartics remain perturbative and that the potential remains sufficiently long-lived up to $\Lambda$.

The thermal history controls both whether the network forms and how its radiation is observed.  Our baseline assumes $T_{\rm max}>T_c$, radiation domination after reheating, entropy conservation, and no later inflationary dilution.  Under these assumptions the earliest emission time is set by the FN transition and determines the high-frequency cutoff.  If $T_{\rm max}<T_c$, no post-inflationary network forms.  If a network forms but is followed by early matter domination, kination, or entropy injection, then $H(T)$, the mapping between emission time and observed frequency, and the redshift weighting in eq.~\eqref{eq:Omega} all change.  Entropy production additionally dilutes both Goldstones and gravitons.  These alternatives can generate observable spectral breaks and should be treated as separate cosmological hypotheses, not hidden inside the standard-network theory band~\cite{Chang:2021afa}.

\clearpage
\section{Extended interpretation of the results}\label{sec:conclusion}
We have investigated how a stochastic cosmological signal can constrain the scale of Froggatt-Nielsen (FN) symmetry breaking and the \emph{algebraic structure of the flavour charges}.  In a global $U(1)_{\rm FN}$ theory with three right-handed neutrinos (RHNs), the same flavon vacuum expectation value that generates hierarchical Yukawa couplings also sets the tension of a global-string network.  The type-I seesaw relates the measured neutrino scale to the flavon vacuum expectation value, which enters the Goldstone dark-radiation and GW predictions.  This gives a possible cosmological test of the flavour texture inferred from masses and mixing.

The charge dependence follows from the factorisation properties of the exponent matrices.  When the Dirac and Majorana suppressions admit the common decomposition in eqs.~\eqref{eq:Dirac_factor_condition} and \eqref{eq:Majorana_factor_condition}, the RHN wave-function factors cancel \emph{exactly} in the full matrix seesaw.  Equation~\eqref{eq:cancel},
\begin{equation}
 m_\nu=-\frac{\sqrt2 v_H^2\eps}{\vphi}
 D_L C_D C_N^{-1}C_D^T D_L,
\end{equation}
shows that this is not a diagonal approximation or an entry-by-entry power-counting accident.  It holds for general complex $C_D$ and nonsingular complex symmetric $C_N$.  The leading scale is then controlled by the lepton-doublet factors, and a unit shift of the common suppression gives the geometric prediction
\begin{equation}
 \vphi(b+1)=\eps^2\vphi(b),
 \qquad
 \frac{\vphi(b)}{\vphi(b+1)}=\eps^{-2}\simeq20.66,
\end{equation}
from eq.~\eqref{eq:factor_geometric_ratio}.  The benchmark sequence in figure~\ref{fig:ql} shifts the lepton-doublet charges by two units at a time and is therefore spaced by $\eps^{-4}$; its spacing agrees with the exact matrix cancellation.  In this regime, the gravitational-wave signal is primarily a probe of the lepton-doublet suppression rather than of the RHN charges themselves. The cancellation is a matrix-level form of the known independence of the light-neutrino matrix from same-sign RHN charges~\cite{Rev:Altarelli2002}. Factorisability alone does not guarantee it, because for universal RHN charges the shift freedom lets the RHN charge reappear in the lepton-doublet vector.

If the Dirac exponents lie on the opposite branch of the absolute values, the RHN factors survive.  The indicator in eq.~\eqref{eq:pijkl} identifies where RHN-charge dependence can survive, while the complete result is fixed by the cofactors and determinant of the full Majorana matrix. When all Dirac exponents lie on the opposite branch, eq.~\eqref{eq:branch_opp} gives the leading power in closed form: the lightest RHN dominates and the scale is controlled by $q_N^{\max}$. For the displayed RHN-sensitive sequence, a unit shift of the common RHN charge changes the inferred scale by approximately
\begin{equation}
 \frac{\vphi(q_N+1)}{\vphi(q_N)}\simeq\eps^{-4}\simeq426.9.
\end{equation}
Figure~\ref{fig:qn} illustrates the consequence: textures with similar charged-lepton structure and viable neutrino observables can be displaced by several orders of magnitude in $\vphi$.  Because the global-string tension scales as
\begin{equation}
 G\mu\simeq\frac{\mathcal N\vphi^2}{8\mpl^2}
\end{equation}
[eq.~\eqref{eq:tension}], the charge shift can have a large effect on the cosmological signal.  A texture can move from a region with an effectively inaccessible signal, through the sensitivity range of planned experiments, to a region challenged by dark-radiation constraints.  The RHN-sensitive branch thus shows that \emph{global-string cosmology retains information about family-dependent RHN charges beyond leading low-energy hierarchy counting}. This information is limited to the effective seesaw power $p_{\rm eff}$. Textures from the two branches with equal $p_{\rm eff}$ predict scales that agree to within the order-one coefficient spread (table~\ref{tab:branches}), so cosmology alone constrains $p_{\rm eff}$ and, within a given branch, $q_N^{\max}$ or the lepton-doublet charges.

We obtain the numerical predictions from the full mass matrices.  We construct the light-neutrino matrix through the stable linear system $M_NX=M_D^T$ and $m_\nu=-M_DX$, rather than through an explicit inverse, and obtain physical Majorana masses through Takagi factorization.  The charged-lepton rotation is kept in $U_{\rm PMNS}=U_{eL}^\dagger U_\nu$, so the comparison with oscillation data is performed in the physical basis.  The analytical rescaling in eq.~\eqref{eq:rescale} then fixes $\vphi$ from the atmospheric mass splitting for each coefficient realization within the fixed-scale approximation.  This procedure separates an exact normalization condition from the remaining flavour information carried by mass ratios, mixing angles, and phases.  It also makes clear why coefficients set to unity are not a sufficient definition of a charge-class prediction: the physically meaningful result is the marginalized distribution $p(\vphi\mid D,\mathcal C)$ in eq.~\eqref{eq:post}.

The distribution in figure~\ref{fig:rhn} also shows why the full mass matrices are needed.  The heaviest RHN mass $M_{N_3}$ does not uniquely determine $\vphi$ because charge suppressions, complex coefficients, and matrix diagonalization all enter the Majorana singular values.  At fixed $M_{N_3}$, distinct flavour textures can therefore imply very different string tensions; conversely, one value of $\vphi$ can support a broad RHN spectrum.  The stochastic background is consequently not a one-parameter measurement of ``the RHN mass''.  Combined flavour and cosmological information is required to identify which texture classes occupy the inferred scale range.

The global symmetry has two consequences for the radiation calculation.  In contrast with local strings, the tension contains the evolving logarithm $\mathcal N$, and loop energy loss is dominated over much of the relevant parameter space by Goldstone emission.  Equations~\eqref{eq:loss} and \eqref{eq:ratio} show explicitly how this particle channel shortens loop lifetimes and suppresses gravitational emission.  The same network sources the dark-radiation density through eqs.~\eqref{eq:rhoa} and \eqref{eq:Neff}.  The GW background and $\Delta N_{\rm eff}$ are correlated predictions from the same network evolution.  Figure~\ref{fig:spectrum} makes the observable consequence explicit by mapping representative factorisable and non-factorisable scales into broadband present-day spectra. Because the two displayed models share $p_{\rm eff}$, their spectra differ only by the order-one factor between their scales. Markedly different experimental regimes correspond to different $p_{\rm eff}$, as in figures~\ref{fig:qn} and \ref{fig:ql}.

The coefficient distributions also enter the interpretation of the plots.  A benchmark curve or median marker establishes the physical mechanism, but it does not by itself exclude an entire charge class.  Quantitative discovery and exclusion statements require coefficient marginalization, flavour weighting, EFT and numerical-quality cuts, and string-network nuisance parameters.  The relevant detector-level quantity is the class probability in eq.~\eqref{eq:PD}, obtained by integrating the posterior over the condition $\mathrm{SNR}_D>\mathrm{SNR}_{\rm th}$, with the SNR defined by eq.~\eqref{eq:SNR}.  This formulation includes the network uncertainties when comparing discrete flavour hypotheses with data and distinguishes detector sensitivity from statistical exclusion.

The result is also complementary to earlier gravitational-wave probes of high-scale neutrino physics and to gauged-FN cosmic strings.  Previous studies established that phase transitions or cosmic strings can reveal an otherwise inaccessible seesaw or $B-L$ scale.  In the FN model the additional question is whether RHN suppressions cancel in the seesaw, and which family-dependent charge classes remain viable once flavour, dark radiation, and the frequency-dependent gravitational-wave signal are considered together.  Relative to a gauged FN symmetry, the global construction introduces the Goldstone channel, a logarithmically evolving tension, and dark-radiation constraints.  These features change both the amplitude and interpretation of the signal, and give a second cosmological observable associated with flavour breaking.

The cosmological interpretation depends on several assumptions.  The predicted network requires the FN symmetry to be restored after inflation and to break subsequently; if the reheating temperature lies below the critical temperature, the displayed signal need not be produced.  Explicit $U(1)_{\rm FN}$ breaking can give the angular mode a mass, attach domain walls to strings, and truncate the network.  Near-Planckian benchmark scales require ultraviolet input, and thermal restoration after inflation is possible only for $\vphi$ below a few times $10^{15}\,$GeV, depending on the choices of our thermal parameters $\lambda_{\phi}$ and $c_T$. The predictions assume a vanishing colour anomaly; otherwise the Goldstone boson is the QCD axion, the network collapses or becomes a stable string-wall system at the QCD epoch, and the post-inflationary axion abundance excludes the scales considered here. Classes with FN-neutral Majorana entries additionally depend on the assumed bare Majorana mass.  Finally, logarithmic network evolution, loop production, and particle-emission efficiencies remain important theory systematics.  A precision analysis must include these uncertainties and check the assumed history against the observed spectrum.

Our analysis shows how global FN strings can probe \emph{flavour architecture}.  The exact cancellation in eq.~\eqref{eq:cancel}, the closed-form exponents of eqs.~\eqref{eq:branch_same} and \eqref{eq:branch_opp}, and their numerical realization in figures~\ref{fig:ql} and \ref{fig:qn} explain the charge dependence of the inferred scale: $\eps^{-2}$ per unit lepton-doublet charge in the same-sign branch and $\eps^{-4}$ per unit $q_N^{\max}$ in the opposite-sign branch.  Figures~\ref{fig:rhn} and \ref{fig:spectrum} show the associated range of RHN masses and breaking scales, together with the broadband spectra.  A future stochastic signal, especially when combined across frequency bands and with dark-radiation and neutrino data, would do more than determine $G\mu$: it could fix the effective seesaw power of the lepton texture and, combined with flavour data that distinguish the branches, discriminate among ultraviolet charge textures.  Conversely, a null result interpreted with the class posterior of eq.~\eqref{eq:PD} would remove natural regions of discrete charge space, and the dark-radiation bound already disfavours the displayed classes with $p_{\rm eff}=-3$. The combined measurements could therefore test both \emph{where} flavour symmetry breaks and \emph{how its family structure is encoded}.

\section{Numerical implementation and analytical checks}\label{app:num}
For each charge assignment, the scan constructs the five exponent matrices defined in section~\ref{sec:model}. Assignments that generate identical ordered exponent matrices, up to simultaneous family permutations and overall charge reversal, are stored as one texture class. For each class, complex coefficients are sampled, all mass matrices are built, the charged matrices are singular-value decomposed, and the symmetric matrices are Takagi decomposed. The scale is obtained from eq.~\eqref{eq:rescale}. Samples failing $M_{N_i}<\Lambda$, $m_\sigma<\Lambda$, perturbativity, or a chosen condition number cut are rejected.

For every accepted flavour sample, the string calculation evaluates $\mu(t)$, solves eq.~\eqref{eq:loss}, integrates eqs.~\eqref{eq:Omega} and \eqref{eq:rhoa}, and computes the cosmological likelihood and detector SNR. For reproducibility, we archive the charge catalogue, priors, random seeds, input likelihoods, and scripts used to regenerate the figures.

\section{Compact analytical benchmark relations}\label{app:bench}
For $\eps=0.22$, the useful numerical powers are $\eps^2=4.84\times10^{-2}$, $\eps^3=1.06\times10^{-2}$, $\eps^4=2.34\times10^{-3}$, $\eps^{-2}=20.66$, and $\eps^{-4}=426.9$. With $m_{\rm atm}=0.05\,$eV, $v_H^2/m_{\rm atm}=6.06\times10^{14}\,$GeV. Hence an effective exponent $p$ in $m_\nu\sim(v_H^2/\vphi)\eps^p$ predicts $\vphi\simeq6.06\times10^{14}\eps^p\,$GeV before order one factors. These powers give a direct check of the scale inferred for each benchmark.

For the string sector, $G\mu\simeq\mathcal N\vphi^2/(8\mpl^2)$. Taking $\mathcal N=70$ gives $G\mu\simeq1.48\times10^{-6}(\vphi/10^{15}\,\mathrm{GeV})^2$; evaluating $\mathcal N$ at late times instead raises this by a factor of up to about two. This relation is only an instantaneous analytical estimate; the final background depends on loop production, Goldstone-dominated decay, and the time dependence of $\mathcal N$.

\IfFileExists{References.bib}{\bibliographystyle{unsrtnat}\bibliography{References}}{%

}
\end{document}

%% file: observables.tex
\begin{table}[htbp]
\centering\small
\resizebox{\textwidth}{!}{%
\begin{tabular}{@{}l c c c c c c l@{}}
\hline\hline
Observable & Central value & $\sigma^{\rm exp}$ & $\sigma^{\rm exp}/O$ & $\sigma_{\rm th}$ & $\sigma_i$ &  Source \\
\hline
$m_e/m_\mu$ & $4.747\times10^{-3}$ & $8.654\times10^{-7}$ & $0.00018$ & $1.0986$ & $1.09861$ & running Yukawa ratio at $M_Z$, $\overline{\rm MS}$ \\
$m_\mu/m_\tau$ & $0.05887$ & $1.121\times10^{-5}$ & $0.00019$ & $1.0986$ & $1.09861$ & running Yukawa ratio at $M_Z$, $\overline{\rm MS}$ \\
$\Delta m^2_{21}/|\Delta m^2_{\rm atm}|$ & $0.02981$ & $7.960\times10^{-4}$ & $0.027$ & $1.0986$ & $1.09894$ & NuFIT 6.0, IC24$+$SK \\
$\sin^2\theta_{12}$ & $0.308$ & $0.012$ & $0.039$ & $1.0986$ & $1.09930$ & NuFIT 6.0, IC24$+$SK \\
$\sin^2\theta_{23}$ & $0.47$ & $0.017$ & $0.036$ & $1.0986$ & $1.09921$ & NuFIT 6.0, IC24$+$SK \\
$\sin^2\theta_{13}$ & $0.02215$ & $5.600\times10^{-4}$ & $0.025$ & $1.0986$ & $1.09890$ & NuFIT 6.0, IC24$+$SK \\
\hline\hline
\end{tabular}}
\caption{Observable values from NuFIT 6.0~\cite{Esteban:2024eli}, with $\sigma_{\rm th}=\rm ln 3$}
\label{tab:likelihood}
\end{table}

%% file: convergence.tex
\begin{table}[htbp]
\centering
\small
\setlength{\tabcolsep}{5pt}
\begin{tabular}{@{}l c c c c c c@{}}
\hline\hline
Quantity & \textbf{A} & \textbf{B} & \textbf{C} & \textbf{D} & \textbf{E} & \textbf{F} \\
 & II-A & II-C & II-E & I-D & I-E & I-F \\
\hline
\multicolumn{7}{@{}l}{\emph{Sampling}} \\[1pt]
prior draws $N$ & 150\,000 & 150\,000 & 150\,000 & 150\,000 & 150\,000 & 150\,000 \\
accepted (after cuts) & 150\,000 & 150\,000 & 150\,000 & 58\,455 & 74\,525 & 150\,000 \\
\multicolumn{7}{@{}l}{\emph{Effective sample size}} \\[1pt]
$N_{\rm eff}$ & 26\,458 & 26\,458 & 26\,458 & 7\,577 & 9\,132 & 20\,764 \\
\multicolumn{7}{@{}l}{\emph{Fit at $\sigma_{\rm th}=\ln3$}} \\[1pt]
$\chi^2_{\rm min}$ (6 observables) & $0.083$ & $0.083$ & $0.083$ & $0.144$ & $0.234$ & $0.144$ \\
median $\chi^2$ & $10.67$ & $10.67$ & $10.67$ & $13.61$ & $14.15$ & $12.91$ \\
\multicolumn{7}{@{}l}{\emph{Prior-weighted fit fraction (evidence)}} \\[1pt]
$Z=\langle e^{-\chi^2/2}\rangle_\pi$, full prior & $0.0424$ & $0.0424$ & $0.0424$ & $0.0116$ & $0.0140$ & $0.0324$ \\
\quad $Z_{\rm max}/Z$ & $1.00$ & $1.00$ & $1.00$ & $3.67$ & $3.04$ & $1.31$ \\
\multicolumn{7}{@{}l}{\emph{Repeated-seed stability: range over 4 seeds [dex]}} \\[1pt]
$v_\phi$ median & $0.0089$ & $0.0089$ & $0.0089$ & $0.0089$ & $0.0107$ & $0.0076$ \\
\multicolumn{7}{@{}l}{\emph{Probabilities and their uncertainty}} \\[1pt]
$P_{\rm BBO}$ & $0.0000$ & $0.998$ & -- & $0.95$ & $1.000$ & $1.000$ \\
\quad $\sqrt{p(1-p)/N_{\rm eff}}$ & $0.0000$ & $0.0002$ & -- & $0.0026$ & $0.0000$ & $0.0000$ \\
\quad seed range & $0.0000$ & $0.0004$ & -- & $0.0034$ & $0.0000$ & $0.0000$ \\
$P_{\rm exc}$ & $0.000$ & $0.001$ & $1.000$ & $0.0001$ & $0.999$ & $1.000$ \\
\quad $\sqrt{p(1-p)/N_{\rm eff}}$ & $0.0000$ & $0.0002$ & $0.0000$ & $0.0001$ & $0.0003$ & $0.0001$ \\
\quad seed range & $0.0000$ & $0.0002$ & $0.0000$ & $0.0001$ & $0.0008$ & $0.0002$ \\
\hline\hline
\end{tabular}
\caption{Sampling convergence, per charge class. The sampler is direct Monte Carlo from the coefficient prior, reweighted by the flavour likelihood, and it runs to a fixed budget \(N\). dex refers to \( \rm log_{10}(\frac{max}{min})\), so dex of 0.0089 corresponds to the maximum and minimum median of \( v_{\phi}\) across seeds agreeing to within around \(2\% \). The Monte Carlo uncertainty is given by \(\sqrt{p(1-p)/N_{\rm eff}}\).The dashes in Model C are in place because this model violates bounds on relativistic degrees of freedom.}
\label{tab:convergence}
\end{table}

%% file: nonfactorcharge.tex
\begin{table}[htbp]
\centering
\small
\setlength{\tabcolsep}{3pt}
\resizebox{\textwidth}{!}{%
\begin{tabular}{@{}l ccc c cc c c c c@{}}
\hline\hline
Model & $q_\ell$ & $q_e$ & $q_N$ & fact.\ & charged leptons $(m_\tau\!:\!m_\mu\!:\!m_e)$ & neutrinos $(m_3\!:\!m_2\!:\!m_1)$ & $v_\phi$ [GeV] & $\mathcal N$ & $G\mu$ & $M_{N_3}$ [GeV] \\
\hline
\textbf{D} & $(3,2,2)$ & $(-2,0,2)$ & $(0,1,1)$ & no & $(1,\,\epsilon^{2},\,\epsilon^{5})$ & $(1,\,1,\,\epsilon^{6})$ & $4.07\times10^{14}$ & $117$ & $4.11\times10^{-7}$ & $9.21\times10^{14}$ \\
\textbf{E} & $(3,2,2)$ & $(-2,0,2)$ & $(0,2,2)$ & no & $(1,\,\epsilon^{2},\,\epsilon^{5})$ & $(1,\,1,\,\epsilon^{10})$ & $1.67\times10^{17}$ & $123$ & $7.27\times10^{-2}$ & $3.26\times10^{17}$ \\
\textbf{F} & $(3,2,2)$ & $(-2,0,2)$ & $(1,2,2)$ & no & $(1,\,\epsilon^{2},\,\epsilon^{5})$ & $(1,\,1,\,\epsilon^{6})$ & $1.96\times10^{17}$ & $123$ & $9.96\times10^{-2}$ & $3.76\times10^{16}$ \\
\hline\hline
\end{tabular}}
\caption{In the non-factorisable regime, we fix the charge of the left handed doublets and right handed singlet and let the charge of the RHN vary.}
\label{tab:nonfac_charge}
\end{table}

%% file: nonfacobservables.tex
\begin{table}[htbp]
\centering
\small
\setlength{\tabcolsep}{3pt}
\resizebox{\textwidth}{!}{%
\begin{tabular}{@{}l cccc c l@{}}
\hline\hline
Model & $\sin^2\theta_{12}$ & $\sin^2\theta_{23}$ & $\sin^2\theta_{13}$ & $\Delta m^2_{21}/|\Delta m^2_{\rm atm}|$ & $\sum m_\nu$ [meV] & verdict \\
\hline
\emph{Measured} & $0.308$ & $0.470$ & $0.0221$ & $0.0298$ & $<64$ & -- \\
\hline
\textbf{D} & $0.19\,[0.08,0.42]$ & $0.53\,[0.26,0.84]$ & $0.037\,[0.015,0.090]$ & $0.0242\,[0.0087,0.0652]$ & $58.0\,[54.9,63.1]$ & undetermined \\
\textbf{E} & $0.19\,[0.08,0.42]$ & $0.53\,[0.26,0.84]$ & $0.037\,[0.015,0.090]$ & $0.0239\,[0.0087,0.0651]$ & $57.9\,[54.8,62.9]$ & excluded \\
\textbf{F} & $0.20\,[0.09,0.42]$ & $0.53\,[0.26,0.83]$ & $0.037\,[0.015,0.087]$ & $0.0249\,[0.0090,0.0678]$ & $58.1\,[54.9,63.2]$ & excluded \\
\hline\hline
\end{tabular}}
\caption{This table has the same models as in table \ref{tab:nonfac_charge}. The values reported is the median followed by the $68\%$ credible interval given the coefficient spread which is shown in the bracketed numbers. Every class is compatible with the data under the adopted likelihood, whose theory tolerance
$\sigma_{\rm th}=\ln3$ represents the order-one Froggatt-Nielsen coefficients.}
\label{tab:flavour-nonfac}
\end{table}

%% file: factorisablecharges.tex
\begin{table}[htbp]
\centering
\small
\setlength{\tabcolsep}{3pt}
\resizebox{\textwidth}{!}{%
\begin{tabular}{@{}l ccc c cc c c c c@{}}
\hline\hline
Model & $q_\ell$ & $q_e$ & $q_N$ & fact.\ & charged leptons $(m_\tau\!:\!m_\mu\!:\!m_e)$ & neutrinos $(m_3\!:\!m_2\!:\!m_1)$ & $v_\phi$ [GeV] & $\mathcal N$ & $G\mu$ & $M_{N_3}$ [GeV] \\
\hline
\textbf{A} & $(-3,-2,-2)$ & $(2,0,-2)$ & $(1,1,1)$ & yes & $(1,\,\epsilon^{2},\,\epsilon^{5})$ & $(1,\,1,\,\epsilon^{2})$ & $2.02\times10^{12}$ & $112$ & $9.67\times10^{-12}$ & $1.04\times10^{12}$ \\
\textbf{B} & $(-1,0,0)$ & $(4,2,0)$ & $(1,1,1)$ & yes & $(1,\,\epsilon^{2},\,\epsilon^{5})$ & $(1,\,1,\,\epsilon^{2})$ & $8.64\times10^{14}$ & $118$ & $1.86\times10^{-6}$ & $4.44\times10^{14}$ \\
\textbf{C} & $(1,2,2)$ & $(6,4,2)$ & $(2,2,2)$ & yes & $(1,\,\epsilon^{2},\,\epsilon^{5})$ & $(1,\,1,\,\epsilon^{2})$ & $3.69\times10^{17}$ & $124$ & $3.56\times10^{-1}$ & $9.17\times10^{15}$ \\
\hline\hline
\end{tabular}}
\caption{This table shows the representative models in Fig. \ref{fig:ql}, where the charges of the left handed doublets and right handed singlets vary.}
\label{tab:charges-fac}
\end{table}

%% file: FactorisableObservables.tex
\begin{table}[htbp]
\centering
\small
\setlength{\tabcolsep}{3pt}
\resizebox{\textwidth}{!}{%
\begin{tabular}{@{}l cccc c l@{}}
\hline\hline
Model & $\sin^2\theta_{12}$ & $\sin^2\theta_{23}$ & $\sin^2\theta_{13}$ & $\Delta m^2_{21}/|\Delta m^2_{\rm atm}|$ & $\sum m_\nu$ [meV] & verdict \\
\hline
\emph{Measured} & $0.308$ & $0.470$ & $0.0221$ & $0.0298$ & $<64$ & -- \\
\hline
\textbf{A} & $0.18\,[0.08,0.38]$ & $0.53\,[0.25,0.83]$ & $0.036\,[0.014,0.083]$ & $0.0297\,[0.0110,0.0778]$ & $59.8\,[56.0,65.8]$ & invisible \\
\textbf{B} & $0.18\,[0.08,0.38]$ & $0.53\,[0.25,0.83]$ & $0.036\,[0.014,0.083]$ & $0.0297\,[0.0110,0.0778]$ & $59.8\,[56.0,65.8]$ & detectable \\
\textbf{C} & $0.18\,[0.08,0.38]$ & $0.53\,[0.25,0.83]$ & $0.036\,[0.014,0.083]$ & $0.0297\,[0.0110,0.0778]$ & $59.8\,[56.0,65.8]$ & excluded \\
\hline\hline
\end{tabular}}
\caption{This table has the same models as in table \ref{tab:charges-fac}. With the same conventions followed in table \ref{tab:flavour-nonfac}}
\label{tab:flavour-fac}
\end{table}

%% file: numerics.tex
\begin{table}[htbp]
\centering
\small
\setlength{\tabcolsep}{5pt}
\begin{tabular}{@{}ll r cccc c c r@{}}
\hline\hline
& & & \multicolumn{5}{c}{median\,/\,maximum, in units of $10^{-16}$} & & \\
\cline{4-8}
Model & Class & accepted & $\delta_N^{\rm Takagi}$ & $\delta_{\rm solve}$ & $\delta_\nu^{\rm sym}$ & $\delta_\nu^{\rm Takagi}$ & $\delta_{\rm fac}$ & $\log_{10}\kappa_2$ & rejected \\
\hline
\textbf{A} & II-A & 150\,000 & $8.8/36$ & $0.57/2.1$ & $1.4/18$ & $8.3/46$ & $205$ & 0.03--3.29 & -- \\
\textbf{B} & II-C & 150\,000 & $8.8/36$ & $0.57/2.1$ & $1.4/18$ & $8.3/41$ & $206$ & 0.03--3.29 & -- \\
\textbf{C} & II-E & 150\,000 & $8.8/38$ & $0.57/2.2$ & $1.4/24$ & $8.3/44$ & $317$ & 0.03--3.29 & -- \\
\textbf{D} & I-D & 58\,455 & $6.8/37$ & $0.26/1.7$ & $1.2/12$ & $7.0/38$ & -- & 0.40--4.03 & 91\,545\,/\,7\,240 \\
\textbf{E} & I-E & 74\,525 & $5.7/36$ & $0.05/0.69$ & $1.2/22$ & $6.9/41$ & -- & 1.53--5.23 & 75\,475\,/\,5\,579 \\
\textbf{F} & I-F & 150\,000 & $6.8/38$ & $0.26/2.0$ & $1.2/12$ & $7.0/37$ & -- & 0.40--4.03 & -- \\
\hline\hline
\end{tabular}
\caption{Numerical validation for every displayed texture class. $\delta_N^{\rm sym}$ is omitted because it vanishes identically since $M_N$ is constructed to be symmetric. $\delta_{\rm fac}$ is the agreement between the direct solve and the factorised form, defined only for factorisable classes. The last column gives the draws failing $M_{N_3}<\Lambda$ and perturbativity.}
\label{tab:numerics}
\end{table}